\documentclass[lettersize,journal]{IEEEtran}
\usepackage{amsmath,amsfonts}
\usepackage{algorithm}
\usepackage{algpseudocode}

\usepackage{array}
\usepackage[caption=false,font=normalsize,labelfont=sf,textfont=sf]{subfig}
\usepackage{textcomp}
\usepackage{stfloats}
\usepackage{url}
\usepackage{verbatim}
\usepackage{graphicx}
\usepackage{cite}
\usepackage{pifont}
\usepackage[percent]{overpic}
\usepackage{multirow}
\usepackage{orcidlink}

\hypersetup{hidelinks}

\begin{document}

\title{Self-Adaptive Auxiliary Cube for Multi-Tenant Slicing in Multi-Layer Computing Power Networks}

\author{Huangxu Ma$^{\orcidlink{0000-0002-5747-1466}}$, Jiawei Zhang$^{\orcidlink{0000-0003-1377-7938}}$\textit{, Member, IEEE}, Zhiqun Gu$^{\orcidlink{0000-0003-4293-9107}}$, Rishu Raj$^{\orcidlink{0000-0002-1971-0614}}$ \textit{, Member, IEEE}, \\Daniel C. Kilper$^{\orcidlink{0000-0003-3542-5335}}$\textit{, Senior Member, IEEE}, and Yuefeng Ji$^{\orcidlink{0000-0002-6618-272X}}$
\thanks{This work was supported by the NSFC project (62271078), State Key Laboratory of IPOC (BUPT) (No. IPOC2022ZT11), Fundamental Research Funds for the Central Universities (No. 2023RC15), BUPT Excellent Ph.D. Students Foundation (CX 2022105), BUPT Innovation and Entrepreneurship Support Programs (2024-YC-A019), Xiaomi Young Talents Program, Science Foundation Ireland (Grant No. 13/RC/2077 P2), and Marie Skłodowska-Curie Actions (Grant No. 101155602). (Corresponding authors: Jiawei Zhang, zjw@bupt.edu.cn.)}
\thanks{Huangxu Ma is with the State Key Laboratory of Information Photonics and Optical Communications, Beijing University of Posts and Telecommunications, 100876, China, and also with the CONNECT Centre, Trinity College Dublin, Dublin 2, Ireland.}
\thanks{Zhiqun Gu, Jiawei Zhang, and Yuefeng Ji are with the State Key Laboratory of Information Photonics and Optical Communications, Beijing University of Posts and Telecommunications, 100876, China.} 
\thanks{Rishu Raj and Daniel C. Kilper are with the CONNECT Centre, Trinity College Dublin, Dublin 2, Ireland.}
}



\maketitle

\begin{abstract}
Multi-layer computing power networks (CPNs) are emerging as important information infrastructures and potential revenue streams for network operators. They support the exponential growth in computing demand by integrating ubiquitous computing resources within their IP/optical multi-layer networks. Efficient network slicing is essential for multi-layer CPNs. It enables multiple tenants (operators) to share resources flexibly and cost-effectively while fulfilling specific isolation criteria for service function chain (SFC) requests within each slice. The critical challenge here is making an efficient network slicing to share resources with tenants and simultaneously meet diverse SFC requirements. In this paper, we investigate a strategy for allocating slice resources among tenants with varying contributions. First, a contribution-weighted optimization (CWO) mechanism is introduced to hierarchically execute weighted optimization based on the contribution ratios of the tenants while fulfilling specific requirements. Second, an incremental request-oriented slice deployment framework, Once-For-All (OFA) is proposed to implement the CWO mechanism and dynamically construct slices by sequential decisions on the deployment of SFC requests. By applying an auxiliary cube (AC) to model the entire SFC deployment process in multi-layer CPNs, OFA enables the joint optimization of the deployment of all virtual nodes and links for each SFC. Furthermore, we utilize a deep reinforcement learning (DRL) agent to adaptively adjust the AC, accompanied by a heterogeneous graph attention network (HGAT) perceptron that distinguishes between rented and potential resources, thereby realizing the OFA-HGAT algorithm. Simulation results indicate that the proposed OFA-HGAT significantly benefits operators by reducing the contribution-weighted average power consumption by 21.2\%, and enhancing the deployment performance for requests. Additionally, we show that OFA-HGAT exhibits robust generalization across various requests and networks. 
\end{abstract}

\begin{IEEEkeywords}
Auxiliary cube (AC), heterogeneous graph attention network (HGAT), multi-tenant slicing, multi-layer networks.
\end{IEEEkeywords}
\IEEEpubidadjcol
\section{Introduction}
\IEEEPARstart{T}{he} increasing popularity of artificial intelligence (AI) products has contributed to the rapid growth in demand for computing resources. This has motivated the exploration of new converged architectures that interconnect and schedule ubiquitous computing resources through optical networks, one example is the multi-layer computing power network (CPN) architecture \cite{itut_cpn,lei2022exploration,Tang9354741Computing}. In multi-layer CPNs, IP-over-WDM networks support traffic grooming and wavelength bypass technologies, enabling fine-grained bandwidth scheduling and direct optical layer connections. These capabilities enhance resource efficiency and transmission quality, establishing IP-over-WDM networks as a promising solution for computing power interconnection \cite{Ma2023JOCN}. 

Co-construction and sharing of computing resources and network infrastructure have emerged as potential business models for multi-layer CPN operators, aiming to reduce deployment costs and operational expenses. These models involve multiple operators contributing to the comprehensive multi-layer CPN infrastructure, managed by a third-party CPN infrastructure manager. The manager allocates computing and bandwidth resources based on the contributions and requirements of each tenant. Network slicing, which supports multiple tenants (i.e., operators), is a key functionality in this model. The manager divides the CPN infrastructure into isolated slices, assigns these slices to tenants, and dynamically allocates computing and bandwidth resources to requests within each slice. 

Designing an efficient solution for resource allocation among slices presents multiple challenges. Firstly, the contributions and resource demands of each tenant vary significantly. Traditional resource allocation schemes are rigid and employ proportional allocation of resources based solely on contributions \cite{7982693,balasubramanian2022mutes}. Hence, these schemes often limit the efficient utilization of limited resources. Therefore, a key challenge is to tailor optimization strategies that fully consider both contributions and request demands. To achieve this, a contribution-weighted optimization (CWO) mechanism is proposed to hierarchically optimize the average rental cost per computing resource requirement for each tenant. Here, the average rental cost is modeled as the total power consumption of all rented equipment in the tenant's slice, divided by the total computing resource demands of the requests \cite{song2013study}. In our work, we refer to this ratio as the average power consumption. Additionally, the specific distribution of requests (modeled as service function chains (SFCs) \cite{Li2023Trans}) served by each tenant, along with their varying resource and isolation requirements, makes the dynamic allocation of resources for slices challenging. For instance, areas hosting high bandwidth requests often encounter limited bandwidth resources. This necessitates the allocation of computing resources near the source nodes to reduce bandwidth consumption. The complexity of resource allocation is further increased by the dynamic establishment of lightpaths and flexible traffic grooming in multi-layer CPNs.

For efficient resource allocation among slices, some studies \cite{Zhang2021Trans, Yu2020JLT, Yu2023Trans, Xiao2024JLT} have treated slices as predefined complete virtual networks and addressed the problem through virtual network embedding (VNE). These studies assume that the virtual network requirements of slices can be determined through simulations \cite{Zhang2021Trans}, function analyses \cite{Yu2020JLT}, demand estimation methods \cite{Yu2023Trans}, and specific considerations such as service protection requirements \cite{Xiao2024JLT}. However, to achieve more flexible and cost-effective slicing, network slicing requirements (especially the topologies of slices) should be considered in conjunction with the embedding strategy and network status \cite{Zhang2017JSAC, Truong2019CL, Li2023Trans}. To this end, some studies dynamically deploy network slices when embedding SFC requests into physical networks, which can be summarized as an incremental request-oriented slice deployment strategy. Here, each SFC is an ordered chain of virtual network functions (VNFs), which are abstracted as virtual nodes (VNs) with specific computing resource requirements. These VNs need to be connected by virtual links (VLs) with specific bandwidth requirements and embedded into CPNs to provide the corresponding services. During embedding, these SFCs may either reuse the rented computing and bandwidth resources of the corresponding slices or rent new resources for their slices. Therefore, the slices are customized and shaped based on the specific requirements and embedding strategies of the SFCs they serve. These slices allow for flexible and efficient network management to meet diverse requests in CPNs. 

To achieve such an incremental request-oriented slice deployment strategy, a series of ``alternate" deployment algorithms (ALTs) have been proposed, including heuristics \cite{Zhang7255258embedding, Zhang2017JSAC, Truong2019CL, Li2023Trans} and deep reinforcement learning (DRL) algorithms \cite{Xu2022Trans,Zhu2022Tran,Ma2023JOCN}. ALTs essentially split the SFC deployment problem into two subproblems—VN embedding and VL routing—and optimize them independently. While effective in simplifying the complicated problem, these approaches achieve only local optimization, as the strong correlation between subproblems limits global optimization due to the lack of holistic coordination. This motivates us to devise a new methodology to address the problem of co-optimizing the embedding of all VNs and the routing of all VLs for each SFC, thereby achieving optimal slice deployment with weighted average power consumption as the optimization objective.

This paper investigates the challenges in resource allocation among slices for multiple tenants with different contributions in multi-layer CPNs. We propose a CWO mechanism that prioritizes tenants contributing more to the CPN infrastructure by optimizing their weighted power consumption per unit of computing resource requirements. To meet diverse SFC requirements regarding isolation and resource demands, we introduce an incremental SFC-oriented slicing composition strategy within the mechanism and propose the Once-For-All (OFA) framework to implement it. OFA achieves incremental slice resource allocation by co-optimizing the embedding of all VNs and the routing of all VLs for each SFC through a single intelligent decision made from a holistic view. This aims for optimal performance in terms of reduced weighted average power consumption. In OFA, the SFC deployment in a multi-layer CPN is modeled as an auxiliary cube (AC) based on graph theory, simplifying SFC deployment to finding the shortest path between specified AC nodes. It employs a DRL agent incorporating a novel heterogeneous graph attention network (HGAT) which perceives potential and rented resources differently. This DRL agent dynamically adjusts the edge weights of the AC according to current SFC requirements and CPN states. Simulation results demonstrate that OFA enabled by HGAT (OFA-HGAT) reduces the contribution-weighted average power consumption of multi-layer CPN by 17.5\% and 21.2\%, in comparison with existing DRL-based ALT baseline and classical heuristic, respectively. Extensive ablation studies highlight the value of each innovation. In addition, OFA-HGAT is shown to generalize well across diverse requests and networks. This novel deployment mechanism and algorithm are expected to enhance cost efficiency and service flexibility for network operators, managers, and end users. 

This paper is a comprehensive extension of our previous work in \cite{Ma2023ECOC}. In this study, we additionally consider the CWO mechanism for handling tenants with varying contributions to achieve differentiated optimization. We introduce constraints to address the diverse requirements of different isolation levels. Furthermore, we conduct extensive simulation analyses and explore the optimization principles of OFA-HGAT, thereby enhancing its interpretability.

The rest of this paper is organized as follows. Section \ref{sec:related_works} reviews related works on network slice deployment. Section \ref{sec:problem_statement} details the architecture of multi-layer CPNs and introduces the CWO mechanism for slice allocation. Sections \ref{sec:slicing_model} and \ref{sec:ofa_algorithm} elaborate on the OFA algorithm, which achieves this mechanism by optimizing the embedding of each SFC request. Section \ref{sec:slicing_model} introduces the architecture of AC for modeling SFCs in multi-layer CPNs, while Section \ref{sec:ofa_algorithm} details the design of the HGAT-enabled DRL agent and how the agent dynamically modifies the AC edge weights for lower weighted costs.  Section \ref{sec:performance_evaluation} presents the simulation results, and finally Section \ref{sec:conclusion} provides concluding remarks for the paper.

\section{Related Works}
\label{sec:related_works}
Slice resource allocation among multiple tenants is a critical challenge for the CPN manager. In this section, we outline the state-of-the-art slice deployment schemes which can be classified into two categories: predefined complete slice deployment and incremental request-oriented slice deployment.

\subsection{Predefined Complete Slice Deployment}
Some research treats slice deployment as a complete VNE. In such a scenario, network slices are predefined virtual networks whose virtual topology and resource requirements can be determined before deployment. Zhang \textit{et al.} \cite{Zhang2021Trans} used the Georgia Tech Internetwork Topology Models (GT-ITM) \cite{Thomas1994GenerationAA} to generate random network topologies for an autonomous driving network slice and a 4K/8K HD video network slice. An online lazy-migration adaptive interface-aware algorithm was proposed for the deployment and migration of these simulated slices. Yu \textit{et al.} \cite{Yu2020JLT} investigated 5G radio access network (RAN) slice mapping over wavelength division multiplexing (WDM) metro aggregation networks, where slices are chain-like topologies obtained by analyzing 5G baseband functional requirements and specific functional split options. They studied a heuristic based on node ranking \cite{Cheng2011NodeRANKING} for isolation-aware slice mapping. Yu \textit{et al.} \cite{Yu2023Trans} obtained the number of network resources needed for a network slice by using the stochastic network calculus (SNC) method, to ensure the end-to-end latency requirement under specific traffic demands. Xiao \textit{et al.} \cite{Xiao2024JLT} generated customized slice topologies based on the different protection level requirements of the slices. The designed slices are then embedded into the substrate network with the proposed mixed integer linear programming (MILP) model and heuristic. The above works consider network slice topology formation and slice mapping as two sequential problems and execute them separately. 

The predefined complete slice deployment approach simplifies the complex slice deployment problem. However, it has two significant limitations. Firstly, the predefined network slices are difficult to adapt to the dynamic SFC requirements in multi-layer CPNs. Excessive or insufficient supply of slice resources leads to a decline in network cost or service quality. Secondly, the design of slice topologies is closely related to network status and slice mapping strategies. So, the decoupling of decision-making processes for slice topology design and slice mapping also adversely impacts resource allocation performance.

\subsection{Incremental Request-Oriented Slice Deployment}
To enable flexible and on-demand slicing resource allocation and service provisioning, instead of treating slices as complete virtual networks, some research investigates an incremental request-oriented slice deployment strategy. In these works, the deployment of each slice is composed of the embedding of a set of SFC requests. Zhang \textit{et al.} \cite{Zhang2017JSAC} investigated the SFC-oriented network slicing problem under resource constraints. They formulated it as a MILP model with two relaxation methods. To meet the requirements of online decision-making, two heuristics were proposed to decouple the VN embedding and the VL routing of SFC into two independent problems. Node ranking based on available computing resources and distance from source and destination nodes was used to perform VN embedding, while VL routing was still solved by linear programming (LP) strategies. Truong-Huu \textit{et al.} \cite{Truong2019CL} proposed an optimization program for SFC-oriented slice deployment, which aimed to minimize the bandwidth and computing resources required for all slices while allowing sharing of VNFs. To simplify the solution, they studied a node ranking scheme which considers the node computing resources, the bandwidth of adjacent links, and the node degree for the VN embedding. Li \textit{et al.} \cite{Li2023Trans} considered the priority-aware admission control of SFC requests within slices and proposed an ILP algorithm that aimed to maximize flow acceptance ratios and minimize network resource costs. Two heuristic algorithms optimized VN embedding by considering the computing cost and transmission cost with a cost stage graph, and the shortest path strategy was adopted to complete VL routing with the consideration of bandwidth usage. Zhang \textit{et al.} \cite{Zhang7255258embedding} addressed the deployment of VNs and VLs in multi-layer CPNs using node ranking and auxiliary graph (AG) \cite{1194824} algorithms, respectively.

To enhance the cooperation between VN embedding and VL routing, DRL was introduced into SFC deployment, and promising results were achieved through comprehensive reward feedback. Xu \textit{et al.} \cite{Xu2022Trans} studied DRL-based SFC mapping in an industrial Internet of things (IoT) scenario. The deep Q-network (DQN) agent was responsible for VN embedding, while VL routing was solved by the shortest path algorithm. Zhu \textit{et al.} \cite{Zhu2022Tran} extended the problem to inter-datacenter elastic optical networks (EONs). Similarly, they used a double DQN (DDQN) agent for VN embedding with a weighted reward function composed of the utilization of the spectrum and the reuse rate of VNFs. A spectral resource provisioning scheme based on maximum frequency slot index was used to find viable spectra for each VL in a path calculated by the shortest path algorithm. In our previous work \cite{Ma2023JOCN}, we explored DRL-based VNF embedding and service scheduling in multi-layer CPNs. However, we were constrained to implementing VL routing in the multi-layer networks using a heuristic-based AG.

The incremental request-oriented slice deployment strategy facilitates the design of network slices during request deployment. By eliminating the need for pre-designed slice topologies, it allows for comprehensive optimization in complex network environments. However, existing heuristics-based and DRL-based algorithms for incremental request-oriented slice deployment (discussed earlier in this subsection) adhere to an ``alternate" deployment order, such as ``VN → VL → VN". Although DRL-based algorithms integrate the optimization objectives for the deployment of VNs and VLs through comprehensive reward functions, they still use separate decision-making algorithms for VNs and VLs. Given the interdependent nature of VNs and VLs deployment, this separation leads to suboptimal overall performance. Moreover, the state-of-the-art schemes do not account for the impact of varying tenant contributions on the optimization strategy.

Our present work focuses on the collaborative optimization of all the VNs and VLs of each SFC request through single intelligent decision-making. This approach supports incremental request-oriented slicing deployment, enhancing integrated network performance. It also meets the requirements for customized weight optimization and varying isolation levels of requests in multi-layer CPNs.



\begin{figure*}[!t]
	\centering
	\includegraphics[width=0.8\linewidth]{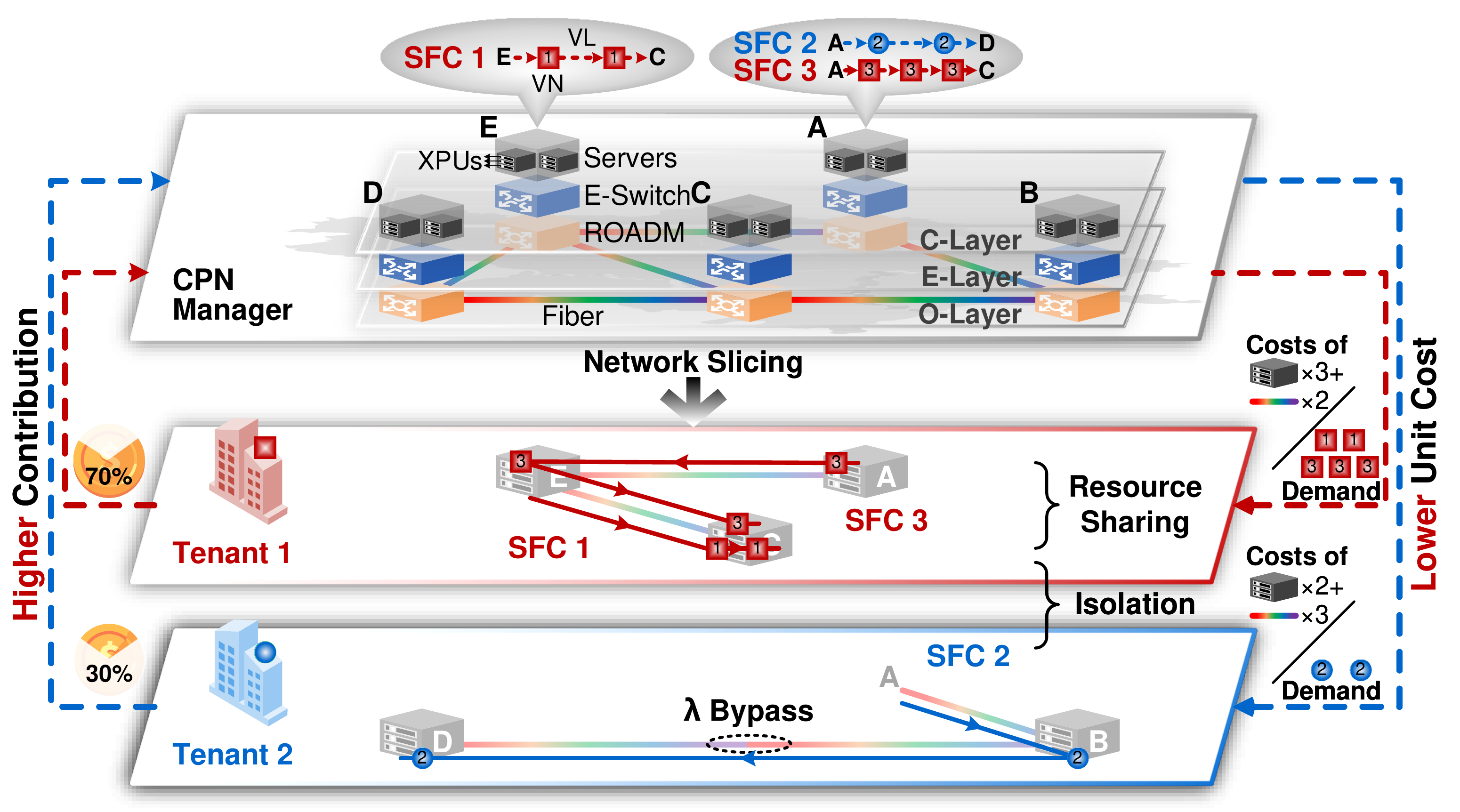}  
	\caption{Tenant 1 and Tenant 2 sharing in a multi-layer CPN depicting the computing (C-Layer), electrical (E-Layer), and optical (O-Layer) layers.}
	\label{fig:CPN}
\end{figure*}

\section{Slicing in Multi-Layer CPNs}
\label{sec:problem_statement}
CPNs are increasingly viewed as a promising evolution of mobile edge computing, enabling more efficient scheduling of ubiquitous computing resources through flexible network interconnection. In this section, we first describe the multi-layer CPN architecture and then introduce the proposed CWO mechanism for slice allocation.

\subsection{Network Scenario}
We consider the IP-over-WDM network as the foundational interconnection technology for multi-layer CPNs investigated in this study. IP-over-WDM technology supports wavelength bypass and traffic grooming, meeting the requirements for large bandwidth and low latency. Moreover, it facilitates fine-grained adjustments necessary for computing interconnections. Fig. \ref{fig:CPN} illustrates the multi-tenant slicing paradigm within a multi-layer CPN, comprising the computing layer (C-Layer), electrical layer (E-Layer), and optical layer (O-Layer). The nodes A, B, C, D and E at the C-Layer are each equipped with multiple servers containing numerous specialized processing units (XPUs), such as graphics processing units (GPUs), to provide computing resources. The E-Layer includes an electrical switch (E-Switch), while the O-Layer features a reconfigurable optical add/drop multiplexer (ROADM) for traffic aggregation and switching within their respective domains. These three layers are vertically interconnected via optical modules and optical fibers. Multiple parallel fibers connect the ROADMs, with each fiber utilizing WDM technology to accommodate multiple wavelengths, thereby substantially enhancing transmission capacity. In this multi-layer CPN architecture, lightpaths can be dynamically established between servers by adjusting the forwarding matrices of the ROADMs, enabling bypass without switching at the E-Layer. 
\begin{figure}[!t]
	\centering
	\includegraphics[width=1\linewidth]{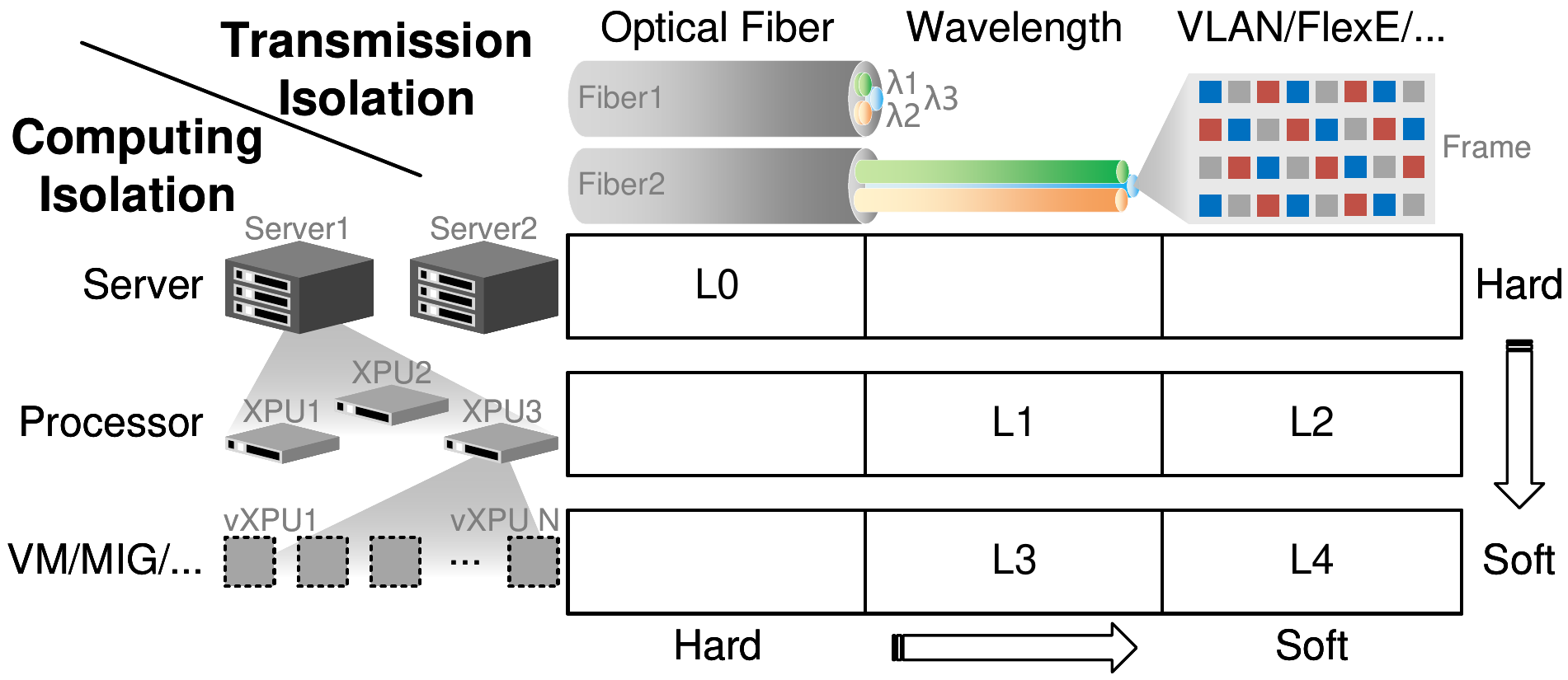}  
	\caption{Example of distinct isolation levels.}
	\label{fig:Isolation}
\end{figure}

In this paper, we consider that the CPN manager oversees the entire multi-layer CPN infrastructure $G^\mathcal{S}=(N^\mathcal{S}, L^\mathcal{S})$, contributed by various operators $O$, such that $N^\mathcal{S}$ is the set of substrate nodes and $L^\mathcal{S}$ is the set of substrate links. Each operator functions as a tenant $o\in \varTheta$, and rents network slice resources from the manager as needed. The requests $R_o$ carried by each operator $o$ that need to be deployed to the corresponding CPN slice are modeled as SFCs. Each SFC request $G^\mathcal{V}_{o,r\in R_o}=(N^\mathcal{V}_{o,r}, L^\mathcal{V}_{o,r})$ has a specified source node $X_{o,r}$ and a destination node $Y_{o,r}$. Additionally, the resource requirements $D^\mathcal{N}_{o,r,k}$ and $D^\mathcal{L}_{o,r,q}$ for each VN $k\in N^\mathcal{V}_{o,r}$ and VL $q\in L^\mathcal{V}_{o,r}$, respectively, are also specified. We consider time-varying CPN scenarios, assuming that each SFC maintains a dynamic requirement over a $T$-hour period to avoid frequent migration. In scenarios where computing resources are plentiful, multiple VNs from an SFC can be co-located on a single server, thus conserving transmission resources that would otherwise be consumed by VLs. Conversely, distributing VNs across different nodes allows for optimal utilization of the fragmented residual computing resources available on servers.

A critical aspect of network slicing is \textit{isolation} which is defined as the ability of the operator to ensure that congestion, attacks, and lifecycle events (e.g., scaling out) on one network slice do not negatively impact other slices. During the allocation of slice resources and deployment of SFCs, distinct isolation level requirements must be met for both computing and transmission domains. Within the computing domain, options include hard isolation (deploying on different servers) and soft isolation (utilizing virtualized execution environments such as virtual machines (VMs) or multi-instance graphics processing units (MIGs)), with intermediate solutions like deploying on different XPUs within the same server. Similarly, for the transmission resource domain, requests can choose from hard isolation (deploying on separate optical fibers), soft isolation (utilizing different wavelengths), or specific configurations like virtual local area networks (VLANs) or flexible Ethernet (FlexE) frames based on statistical multiplexing. Based on customized requirements, the following isolation levels are primarily employed in CPNs, as illustrated in Fig. \ref{fig:Isolation}. The L0 level is suitable for isolating operators, involving separate servers and optical fibers for each slice to prevent interference between tenants. For SFC $r$ within slice $o$ with high security or service quality requirements, such as AI-driven telemedicine, $\varGamma_{o,r}=$ L1 level isolation should be applied using separate XPUs and wavelengths. For SFCs with special isolation needs in computing or transmission domains, such as those safeguarding training data or model security, $\varGamma=$ L2 or L3 level isolation strategies can be chosen based on specific requirements, achieving a better balance among flexibility, efficiency, and service quality. Requests that do not require high security, such as metaverse games, can utilize $\varGamma=$ L4 level soft isolation, which enhances resource utilization efficiency.

\subsection{CWO Mechanism for Slice Allocation}
To ensure the smooth operation of the SFCs carried by each tenant and to tailor resource allocation based on different contributions, we formulate a CWO mechanism for slice allocation. This mechanism incorporates the contribution ratio of each operator as its optimization weight, aiming to optimize the average power consumption for each tenant according to their respective priorities.
\begin{figure*}[!t]
	\centering
	\includegraphics[width=1\linewidth]{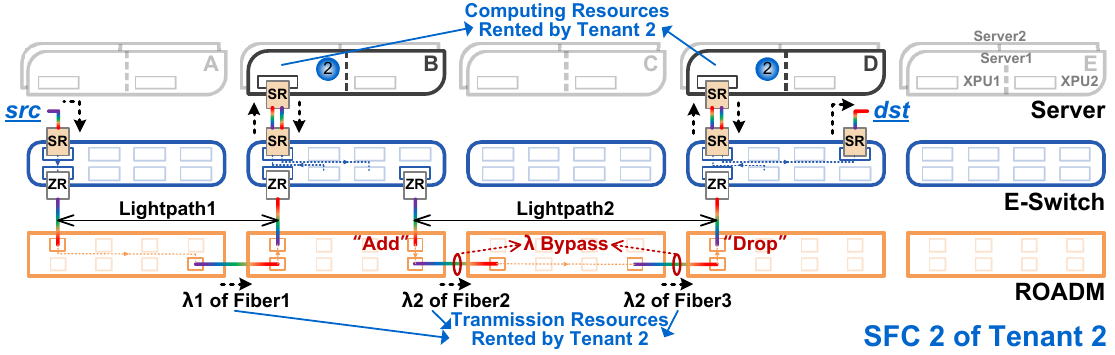}  
	\caption{Power consumption model of multi-layer CPN.}
	\label{fig:Energy}
\end{figure*}
We model the operating costs charged by managers to tenants using a power consumption model, where wavelength and XPU are considered the minimum granularity. Specifically, we focus on the core equipment within the CPN, including servers, E-switches, ROADMs, and optical modules\footnote{We need to state that while normally these resources are not activated and deactivated over time, we model such a dynamic power situation to evaluate the potential savings that can be achieved if such functionality is supported. Some vendors are working on such deep sleep mode capabilities and may be widely offered in the future.}. These are described below.

\textbf{Server}: Each server contains multiple XPUs providing specific computing resources. These XPUs are deployed on a single motherboard and managed centrally by a central processing unit (CPU). When a server is activated along with several XPUs (each providing $C^\mathcal{N}$ TFLOPS\footnote{TFLOPS stands for Tera Floating Point Operations Per Second. It is a measure of computing resources.}), its power consumption is denoted as the sum of the server's basic power consumption $P^c$ (including the motherboard, memory, CPU, etc.) and the power consumption of each XPU $P^x$, multiplied by the number of activated XPUs. We assume that all the XPUs assigned to slices run excessively to meet the peak workload demands, thus charging tenants for power consumption at maximum load.

\textbf{E-switch}: Data transmission through a port activates the corresponding E-switch port. For instance, an activated port may be connected to a server with an activated XPU or a ROADM degree performing an ``add" or ``drop" operation. The power consumption of an E-switch is proportional to the number of active ports, $P^e$ per port. Similarly, we assume that the CPN manager calculates the power costs charged to tenants based on the maximum additional power consumption after activation.

\textbf{ROADM}: The power consumption of a colorless, directionless, contentionless ROADM (CDC-ROADM) exhibits a linear relationship with its opened node degree \cite{rivas2015cost,xiao2021energy}, defined by the number of occupied optical fiber pairs connected to the client side. Thus, when a single optical fiber is occupied (i.e., at least one wavelength is in use within this fiber.), we consider the source and destination ROADMs each activate half of a degree and each incur half of the total power consumption $P^d$ associated with that degree. This power consumption is contributed by a boost amplifier, a pre-amplifier, and several wavelength selective switches (WSSs) in a pair of ROADMs.

\textbf{Optical Module}: Optical modules with a capacity of $C^\mathcal{L}$ Gbps are used for optical-electrical-optical (OEO) conversions of transmitted data. We assume that short-reach optical modules (SRs) with power consumption $P^s$ connect local XPUs within servers and E-switches, while extend-reach optical modules (ZRs) with power consumption $P^z$ connect E-switches deployed in different nodes via ROADMs.   

Fig. \ref{fig:Energy} illustrates the power consumption of SFC 2 when the CPN manager deploys Tenant 2's slice (refer Fig. \ref{fig:CPN}). The source and destination nodes of SFC 2 are Nodes A and D, respectively. The two VNs are deployed on XPU 1 of Server 1 in Node B and XPU 1 of Server 1 in Node D. Moreover, VL 1 from Node A to Node B and VL 2 from Node B to Node D are both carried over one-hop lightpaths, referred to as Lightpath 1 and Lightpath 2, respectively. Lightpath 1 is carried by $\lambda_1$ and performs ``add" and ``drop" operations in Node A and B, respectively. Lightpath 2 bypasses the ROADM of Node C, thus occupying two optical fibers with the same wavelength $\lambda_2$. In this process, Tenant 2 is assigned two servers with two XPUs and three fibers with two lightpaths. For each activated XPU, a pair of SRs and an E-switch port are activated simultaneously, increasing the power consumption by $P^\alpha$, which is expressed as
\begin{equation}
	P^\alpha = P^x + 2P^s + P^e
	\label{Eq.Energy_XPU}
\end{equation}
When a server is occupied for the first time, the server's basic power consumption $P^\beta$ is obtained as
\begin{equation}
	P^\beta = P^c
	\label{Eq.Energy_SERVER}
\end{equation}
The establishment of a lightpath entails the inclusion of a pair of E-switch ports and two ZRs. Hence, the corresponding power component that is added to the total power consumption of the CPN is expressed as
\begin{equation}
	P^\gamma = 2P^z +2P^e
	\label{Eq.Energy_Lightpath}
\end{equation}
Similarly, when a new optical fiber is occupied, the incremental power is given as 
\begin{equation}
	P^\delta = P^d
	\label{Eq.Energy_link}
\end{equation}
In addition, the total power consumption of Tenant $o$'s slice is obtained as
\begin{equation}
	\widehat{P}_o = \widehat{\varLambda}^\alpha_o P^\alpha + \widehat{\varLambda}^\beta_o P^\beta + \widehat{\varLambda}^\gamma_o P^\gamma + \widehat{\varLambda}^\delta_o P^\delta
	\label{Eq.Energy_Total}
\end{equation}
where $\widehat{\varLambda}^\alpha_o$, $\widehat{\varLambda}^\beta_o$, $\widehat{\varLambda}^\gamma_o$, and $\widehat{\varLambda}^\delta_o$ denote the number of activated XPUs, servers, lightpaths and optical fibers, respectively. Moreover, the expected computing resource required by each tenant $o$ is computed using
\begin{equation}
	\widehat{D}^\mathcal{N}_o = \sum_{r\in R_o} \begin{cases} 
		\lceil{\sum_{k\in N^\mathcal{V}_{o,r}}\frac{D^\mathcal{N}_{o,r,k}}{C^\mathcal{N}}}\rceil C^\mathcal{N} & \text{if } \varGamma_{o,r}=\mathrm{L1} \vee \mathrm{L2} \\ 
		\sum_{k\in N^\mathcal{V}_{o,r}}{D^\mathcal{N}_{o,r,k}} & \text{if } \varGamma_{o,r}=\mathrm{L3} \vee \mathrm{L4} 
	\end{cases}
	\label{Eq.Expect_Computing}
\end{equation}
Note that, for SFCs requiring high isolation of computing resources ($\varGamma=$ L1 $\vee$ L2), the expected computing resource demand should be rounded up to the nearest whole XPU unit as shown above in Eq. (\ref{Eq.Expect_Computing}). Finally, the average power consumption of each tenant $o$ is obtained as
\begin{equation}
	U_o = \frac{\widehat{P}_o}{\widehat{D}^\mathcal{N}_o}
	\label{Eq.Unit_Energy}
\end{equation}
We aim to minimize the average power consumption weighted by the respective contribution ratios $W_o$. Hence, the optimization objective is expressed as
\begin{equation}
	\mathrm{min}\left(\sum_{o\in \varTheta}{W_o U_o}\right)
	\label{Eq.Optim}
\end{equation}
By minimizing this objective function, tenants with higher contributions benefit from prioritized power consumption optimization, leading to lower rental costs. This approach enhances resource utilization efficiency, as illustrated in Fig. \ref{fig:CPN}.

\section{Auxiliary Cube for Slice Deployment Modeling}
\label{sec:slicing_model}

\begin{figure}[!t]
	\centering
	\includegraphics[width=1\linewidth]{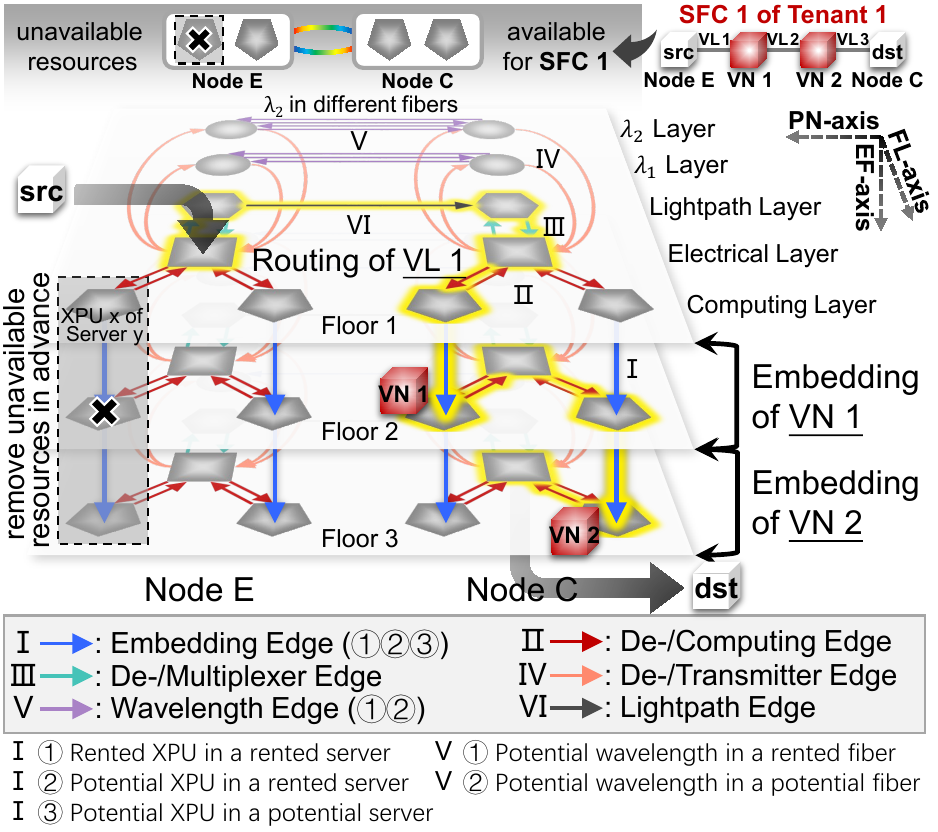}  
	\caption{Illustration of an AC for SFC 1 with two VNs deployed in a two-node CPN (Node E and C).}
	\label{fig:AC}
\end{figure}

\begin{algorithm}[h]  
	\caption{AC-based SFC Deployment.}  
	\label{Alg:ac_routing}
	\begin{algorithmic}[1]  
		\Require  
		CPN $G^\mathcal{S}=(N^\mathcal{S},L^\mathcal{S})$, SFC $G^\mathcal{V}_{o,r}=(N^\mathcal{V}_{o,r},L^\mathcal{V}_{o,r})$
		\Ensure
		SFC embedding scheme in multi-layer CPN  
		\State construct AC for $G^\mathcal{V}_r$ in $G^\mathcal{S}$
		\State assign weights to different types of edges in AC
		\State initialize accumulated distance $\varOmega_i\leftarrow \infty, \forall i\in N^\mathcal{S}$, and  single-floor distance $\varPsi_{i,j}\leftarrow \infty, \forall i,j\in N^\mathcal{S}$
		\For{Floor $n \leq |N^\mathcal{V}_r|+1$}
		\If {$n = 1$} 
		\State $I\leftarrow $\{source node $X_{o,r}$ of $G^\mathcal{V}_{o,r}$\}, $J\leftarrow $\{all nodes in $G^\mathcal{S}$\}
		\ElsIf {$n = |N^\mathcal{V}_r|+1$ } 
		\State $I\leftarrow$\{all nodes in $G^\mathcal{S}$\}, $J\leftarrow$\{destination node $Y_{o,r}$ of $G^\mathcal{V}_{o,r}$\}
		\Else 
		\State $I,J\leftarrow$\{all nodes in $G^\mathcal{S}$\}
		\EndIf
		\State convert node numbers in $I,J$ to the corresponding vertex numbers at the electrical layer of Floor $n,n+1$ in AC, respectively
		\For {source vertex $i \in I$}
		\State restore the temporary CPN state $G^\mathcal{S}$ (if $n=1$) or $G^\mathcal{S}_i$ of vertex $i$ from Floor $n-1$ (otherwise)
		\State adjust the connections of WLEs and LPEs in the AC, and update the types and weights of edges on Floor $n$ and $n+1$ based on the restored CPN state, considering the occupation of optical fibers, lightpaths, servers, and XPUs
		\State remove unavailable XPU vertices and lightpath edges for VN $n$ and VL $n$ on Floor $n$
		\For {destination vertex $j \in J$}
		\State run Dijkstra between $i$ on Floor $n$ and $j$ on Floor $n+1$, save the shortest single-floor distance to $\varPsi_{i,j}$
		\If {$\varOmega_j>\varOmega_i+\varPsi_{i,j}$}
		\State update accumulated distance between the corresponding vertex of $X_{o,r}$ at the electrical layer of Floor $1$ and vertice $j$ on Floor $n$: $\varOmega_j\leftarrow \varOmega_i+\varPsi_{i,j}$
		\State save the updated temporary CPN state $G^\mathcal{S}_j$ of vertex $j$ from Floor $n$ with newly occupied optical fibers, lightpaths, servers, and XPUs
		\EndIf
		\EndFor
		\EndFor
		\EndFor
		\If {no path is found or the path distance is $\infty$ in AC}
		\State \Return {failed to embed the SFC}
		\Else
		\State translate the path in AC to SFC embedding scheme
		\State \Return {SFC embedding scheme} 
		\EndIf
	\end{algorithmic}  
\end{algorithm}

In this section, we elucidate the AC framework used to model SFCs in multi-layer CPNs. To simplify dynamic slice deployment, we adopt an incremental request-oriented slice deployment strategy. This strategy allocates new resources to the respective slice while simultaneously determining the deployment plan for each SFC request with specific isolation requirements in multi-layer CPNs. Each SFC embedding may either reuse previously rented resources of the corresponding slice or rent new resources to expand the slice. The complexity of the SFC embedding problem arises from the need for joint decision-making across the C-Layer, E-Layer, and O-Layer. To avoid sub-optimal solutions from independent layer adaptations and to improve the collaborative optimization of the embedding of VNs and the routing of VLs, we model each SFC deployment within a slice as a three-dimensional AC. Fig. \ref{fig:AC} illustrates an example of SFC 1 with two VNs deployed in a two-node CPN (Node E and C). These nodes are interconnected by four unidirectional optical fibers carrying two wavelengths ($\lambda_1$ and $\lambda_2$). Each node is equipped with a server containing two XPUs (represented by pentagons in Fig. \ref{fig:AC}). 

The AC has three axes in three dimensions: the physical node axis (PN-axis), the functional layer axis (FL-axis), and the embedding floor axis (EF-axis). The PN-axis represents the number of physical nodes in the CPN. The FL-axis is subdivided into the computing layer, electrical layer, lightpath layer, and multiple wavelength layer ($\lambda$ layer). These layers respectively represent the vertices for XPUs, E-switches, the corresponding ROADM ports for established lightpaths and potential wavelengths that are not yet occupied. On each floor comprising the PN-axis and FL-axis, five types of edges connect the vertices. The de-/computing edges (De-/CPE) are the edges connecting XPU vertices at the computing layer and E-switch vertices at the electrical layer. The de-/multiplexer edges (De-/MXE) and de-/transmitter edges (De-/TRE) are connected from the E-switch vertices to the transmit and receive ROADM ports corresponding to the lightpaths at the lightpath layer and wavelengths at each $\lambda$ layer. A lightpath edge (LPE) is drawn between vertices at the lightpath layer if there is a lightpath established between the two nodes. The wavelength edges (WLE) connect vertices at the $\lambda$ layer if the wavelength between the two nodes is unoccupied. At initialization, the floor is replicated into $|N^\mathcal{V}_{o,r}|+1$ copies and the corresponding XPU vertices of each adjacent layers are connected by embedding edges (EBE) in the EF-axis, where $|N^\mathcal{V}_{o,r}|$ is the number of VNs for the current SFC $r$ in tenant $o$, resulting in three layers in this case. 

Using the AC model, SFC deployment is simplified to a shortest path problem in a dynamic multistage graph. We address this problem by dynamic programming and Dijkstra algorithm with the source vertex at the electrical layer on Floor 1 and the destination vertex at the electrical layer on Floor $|N^\mathcal{V}_{o,r}|+1$. In the shortest path, the segment between Floors $n$ and $n+1$ represents the mapping of VN $n$ to a specified XPU within a designated server, while the segment on Floor $n$ represents the routing scheme for VL $n$, including both existing and newly established lightpaths. Different optimization goals can be achieved by modifying the AC edge weights. For power consumption optimization, an intuitive static edge weight configuration assigns each type of edge weight to the power consumption of the corresponding physical entity, as explained below.

\textbf{EBE}: Static edge weights for EBEs are set in three cases. For XPUs already rented by the corresponding slice, $H^\mathrm{I}$\textsuperscript{\ding{172}}$=\tau (\tau\rightarrow 0)$ is assigned, as this embedding does not introduce new power consumption. For unoccupied XPUs in rented servers, $H^\mathrm{I}$\textsuperscript{\ding{173}}$=P^\alpha$ is assigned. If the server is not yet activated, $H^\mathrm{I}$\textsuperscript{\ding{174}}$=P^\alpha + P^\beta$ is used. 

\textbf{De-/TRE}: When routing involves a pair of TRE and DeTRE, a lightpath is being established. The weight of De-/TRE is then set to $H^\mathrm{IV}=P^\gamma/2$.

\textbf{WLE}: Edge weights for WLEs are set based on the activation status of the optical fiber where the wavelength is located. If the corresponding fiber is not occupied, the weight is $H^\mathrm{V}$\textsuperscript{\ding{172}}$=P^\delta$, otherwise it is $H^\mathrm{V}$\textsuperscript{\ding{173}}$=\tau$.

\textbf{De-/CPE, De-/MXE, LPE}: The weights of De-/CPE ($H^\mathrm{II}$), De-/MXE ($H^\mathrm{III}$), LPE ($H^\mathrm{VI}$) are all set to $\tau$, as the power consumption is already fully accounted for by the other types of edges.

Algorithm \ref{Alg:ac_routing} details the procedure for embedding an SFC $G^\mathcal{V}_{o,r}$ into the CPN $G^\mathcal{S}$ using an AC. We start by constructing the AC with predefined edge weights as shown in lines 1 and 2. The algorithm employs a dynamic programming strategy to recursively compute the shortest path from the source E-switch vertex to the destination E-switch vertex floor by floor. The two distance metrics, $\varOmega$ and $\varPsi$, are iteratively updated through each layer until reaching the destination E-switch vertex. Here, $\varOmega$ records the distance from the source E-switch vertex to each next layer's E-switch vertices that are connected to candidate XPU vertices at each current layer (forming the destination vertex set $J$ of the current layer). Moreover, $\varPsi$ records the distance within each layer from the destination vertex set $I$ of the previous layer to the destination vertex set $J$ of the current layer. Before calculating the shortest path on each floor, it is necessary to update the WLE and LPE link connections, as well as the link categories and edge weights at that floor, based on the latest corresponding CPN state $G^\mathcal{S}$. We remove the unavailable XPUs and lightpaths for the current VN and VL in AC as shown in line 16. The following scenarios are taken into account: (1) the remaining resources of these specific XPUs or lightpaths are less than the demand; (2) these XPUs or lightpaths are already rented by its tenant, but this SFC has conflicting isolation requirements with these resources; and (3) these XPUs or lightpaths have already been allocated to other tenants. After updating $\varOmega$ and $\varPsi$, the newly activated fibers, lightpaths, servers, and XPUs are then updated to the subsequent floor as shown in lines 21 and 14 until reaching the destination. If a viable path is finally found in AC, it is then translated into the deployment of all the VNs (the segments between each two floors) and VLs (the segments on each floor) of the SFC request. The newly rented XPUs and established lightpaths are finally added to the corresponding slice.

\section{OFA-HGAT Algorithm}
\label{sec:ofa_algorithm}

\begin{figure*}[!t]
	\centering
	\includegraphics[width=1\linewidth]{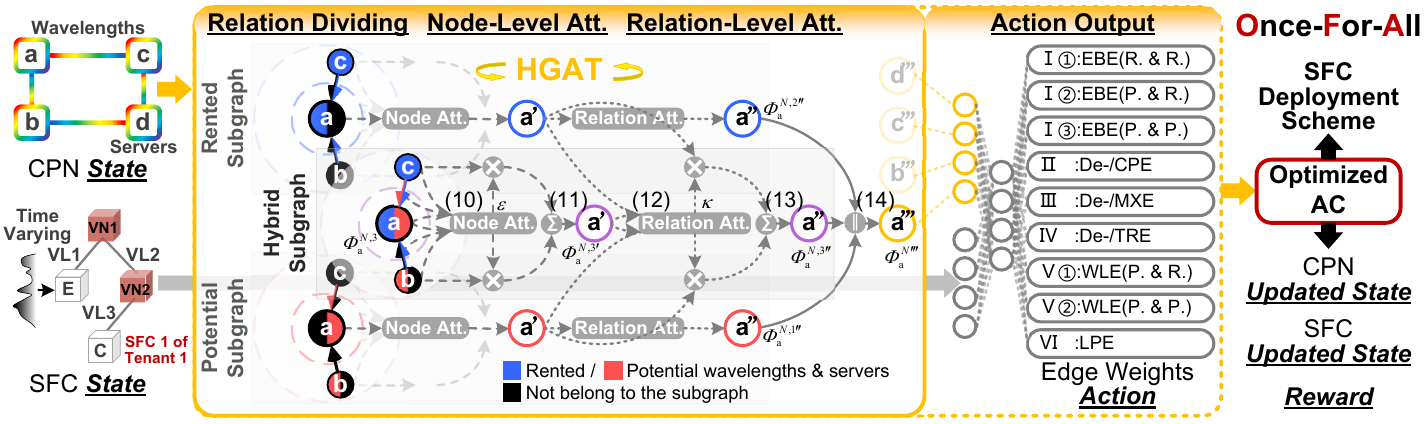}  
	\caption{The overall structure of OFA-HGAT.}
	\label{fig:HGAT}
\end{figure*}

The static edge weights configuration, though intuitive and straightforward to implement for power consumption optimization, applies uniform weights across all requests regardless of different requirements and tenant contributions. This uniformity impairs the AC's ability to achieve an optimal weighted slice deployment scheme, leading to a decline in overall performance. The objective of OFA is to assign appropriate edge weights within the AC to accommodate varing SFC requests. Thus, AC with dynamically updated edge weights can achieve optimal deployment for the SFC. Fig. \ref{fig:HGAT} illustrates the overall architecture of the OFA framework.

Within the OFA framework, a DRL system with an HGAT-enabled agent is deployed. This agent dynamically adjusts the edge weights of the AC model, considering the comprehensive state of the CPN and the specific requirements of each SFC request. This adjustment supersedes line 2 of Algorithm \ref{Alg:ac_routing} and is depicted in Fig. \ref{fig:HGAT}. The optimized AC-based environment is then responsible for the complete deployment of the respective SFC, as introduced in Section \ref{sec:slicing_model}. Upon completing the deployment of a request, the resources occupied by the corresponding slice are updated accordingly. The embedding process of the SFCs, accounting for varying contributions, is optimized at different levels through a reward function weighted by distinct optimization weights. In this section, we first describe the interface design of the OFA-HGAT algorithm, and then explain how the HGAT-enabled DRL agent minimizes the associated costs by dynamically adjusting the edge weights of the AC. In the end, we present a time complexity analysis of the OFA-HGAT algorithm.

\subsection{Interface Design}
There are three core interfaces in the OFA-HGAT algorithm, namely, the state representation, the action definition, and the reward function. These interfaces are used for the interaction between the HGAT-enabled agent and the AC-based environment, as detailed below. 

\textbf{State Representation}: The state $\widehat{s}$ denotes the information that the agent can extract from the environment within a DRL framework. A comprehensive state representation aids the agent in distinguishing various scenarios and making informed decisions. Two states are considered here: the CPN state and the SFC state. The CPN state encompasses its topology $G^\mathcal{S}$, the remaining computing resources of each XPU (an $|N^\mathcal{S}| \times \rho \times \chi \times T$ matrix, where $\rho$ and $\chi$ indicate the number of servers per node and the XPUs per server, respectively), and the bandwidth resources of established lightpaths and unoccupied wavelengths over a $T$-hour period (an $|N^\mathcal{S}| \times |N^\mathcal{S}| \times \nu \times \omega \times T$, where $\nu$ and $\omega$ indicate the number of optical fibers per link and wavelengths per fiber, respectively). Note that the CPN state excludes resources unavailable for the current SFC, as described in Section \ref{sec:slicing_model}. For the current SFC $r$ belonging to tenant $o$ with $|N_{o,r}^\mathcal{V}|$ VNs, the time-varying requirements of each VN (an $|N_{o,r}^\mathcal{V}|\times T$ matrix) and each VL (an $(|N_{o,r}^\mathcal{V}|+1)\times T$ matrix) in $G^\mathcal{V}_{o,r}$, the One-Hot encoded source node $X_{o,r}$ (a $1\times N^\mathcal{S}$ matrix), destination node $Y_{o,r}$ (a $1\times N^\mathcal{S}$ matrix), the tenant number (a $1\times |\varTheta|$ matrix), and the specific isolation level requirement (a $1\times 4$ matrix representing four SFC isolation levels) compose the SFC state.

\textbf{Action Definition}: The action $\widehat{a}$ specifies edge weights selected from a continuous action space of $[0, 1)$. These edge weights are of nine types, namely, $H^\mathrm{I}$\textsuperscript{\ding{172}}$, H^\mathrm{I}$\textsuperscript{\ding{173}}$, H^\mathrm{I}$\textsuperscript{\ding{174}}$, H^\mathrm{II}, H^\mathrm{III}, H^\mathrm{IV}, H^\mathrm{V}$\textsuperscript{\ding{172}}$, H^\mathrm{V}$\textsuperscript{\ding{173}}, and $H^\mathrm{VI}$. The action selected by the agent is then updated to the AC for the following embedding of SFC $r$. 

\textbf{Reward Function}: The agent receives reward feedback from the environment through each interaction, guiding the optimization direction for the contribution-weighted average power consumption in Eq. (\ref{Eq.Optim}). When an SFC is successfully deployed by the optimized AC in OFA, the reward feedback $\widehat{r}$, which is the weighted negative value of the additional power consumption for the current SFC deployment, which can be considered as the contribution of this SFC to the overall optimization objective. The reward function is expressed as
\begin{equation}
	\widehat{r}=-W_o(\varLambda^\alpha_{s,r}P^\alpha+\varLambda^\beta_{s,r}P^\beta+\varLambda^\gamma_{s,r}P^\gamma+\varLambda^\delta_{s,r}P^\delta)/\widehat{D}_o^\mathcal{N}
	\label{Eq.reward}
\end{equation}
where $\varLambda^\alpha_{o,r}, \varLambda^\beta_{o,r}, \varLambda^\gamma_{o,r}, \varLambda^\delta_{o,r}$ are the number of the newly activated XPUs, servers, lightpaths, and optical fibers, respectively, for SFC $r$ in the slice of Tenant $o$. Moreover, $W_o$ is the contribution ratio of Tenant $o$, and $\widehat{D}_o^\mathcal{N}$ is the total computing resource requirements of this tenant. The reward function not only aims to reduce CPN power consumption but also enables customized optimization based on different contribution weights. We assign a penalty value $\widehat{r}$ of $-10$ if no feasible path is found after updating the edge weights $\widehat{a}$ in the AC.

\subsection{HGAT-Enabled Agent}
Considering the varying contributions of rented and potential XPUs and lightpaths to power consumption, we transform the CPN topology into a heterograph, assigning different attributes to rented and potential resources. For efficient feature extraction of the CPN state, we employ HGAT which is characterized by the synergy of node-level attention and relation-level attention. Node-level attention learns the importance of neighboring nodes, while relation-level attention captures the relationships among resources with different attributes. As shown in Fig. \ref{fig:HGAT}, the workflow of the HGAT-enabled agent consists of four parts. These are elucidated below.

\textbf{Relation Dividing}: After removing the unavailable resources for the current SFC, the CPN represented as a heterograph is divided into three subgraphs according to the attributes, including a potential subgraph $G^{\mathcal{S},g=1}$ with potential resources, a rented subgraph $G^{\mathcal{S},g=2}$ with rented resources, and a hybrid subgraph $G^{\mathcal{S},g=3}$ with all resources. For each subgraph $G^{\mathcal{S},g}$, the node message $\varPhi^{\mathcal{N},g}_{i}$ for each node $i\in N^\mathcal{S}$ is initialized to the remaining computing resources of all XPUs in all servers within this node, while resources not belonging to $G^{\mathcal{S},g}$ are set to zero. Similarly, the edge message $\varPhi^{\mathcal{L},g}_{i,j}$ for each link $(i,j)$, encompassing established lightpaths and unoccupied wavelengths, is initialized to the remaining bandwidth resources.

\textbf{Node-Level Attention}: For each subgraph $G^{\mathcal{S},g}$, the node-level attention score $\varepsilon_{i,j}^g$ from node $i$ to $j$ is calculated as
\begin{equation}
	\varepsilon_{i,j}^g=\mathrm{Softmax}_j^g(\mathrm{LeakyReLU}({\vec{\sigma^g}}^\mathtt{T} \varUpsilon_1^g[\varPhi^{\mathcal{N},g}_i||\varPhi^{\mathcal{L},g}_{i,j}||\varPhi^{\mathcal{N},g}_j]))
	\label{eq.nodelevel_att}
\end{equation}
This takes into account both their node messages $\varPhi^{\mathcal{N},g}_{i}$, $\varPhi^{\mathcal{N},g}_{j}$ and the edge message $\varPhi^{\mathcal{L},g}_{i,j}$. The updated message for node $i$ is given by the attention-weighted sum of all neighbors $\aleph_i$, and is expressed as 
\begin{equation}
	\varPhi^{\mathcal{N},g\prime}_i=\sum_{j\in \aleph_i}\varepsilon_{i,j}^g \varUpsilon_2^g \varPhi^{\mathcal{N},g}_j
	\label{eq.nodelevel_sum}
\end{equation}

\textbf{Relation-Level Attention}: The relation-level attention score $\kappa^i_{g,q}$ between each two subgraphs $G^{\mathcal{S},g}$, $G^{\mathcal{S},q}$ of node $i$ is obtained by
\begin{equation}
	\kappa_{g,q}^i=\mathrm{Softmax}_q^i(\mathrm{ReLU}({\vec{\varsigma^i}}^\mathtt{T} \varUpsilon_3^i[\varPhi^{\mathcal{N},g\prime}_i||\varPhi^{\mathcal{N},q\prime}_i]))
	\label{eq.relationlevel_att}
\end{equation}
Node messages considering relationships between subgraphs are updated using
\begin{equation}
	\varPhi^{\mathcal{N},g\prime\prime}_i=\sum_{q\in \{1,2,3\}}\kappa_{g,q}^i \varUpsilon_4^i \varPhi^{\mathcal{N},q\prime}_i
	\label{eq.relationlevel_sum}
\end{equation}
Here, $\vec{\sigma}$, $\vec{\varsigma}$, and $\varUpsilon_{1/2/3/4}$ are trainable matrices. The corresponding node messages of all subgraphs are finally concatenated as
\begin{equation}
	\varPhi^{\mathcal{N}\prime\prime\prime}_i=[\varPhi^{\mathcal{N},1\prime\prime}_i||\varPhi^{\mathcal{N},2\prime\prime}_i||\varPhi^{\mathcal{N},3\prime\prime}_i]
	\label{eq.final_concat}
\end{equation}

\textbf{Action Output}: After multiple message update iterations by HGAT, the node messages $\varPhi^{\mathcal{N}\prime\prime\prime}$ of the CPN and the SFC state are concatenated and fed into a set of fully connected neural networks (FCNNs). The output values are then scaled to the range of [0, 1) to serve as the optimized AC edge weights.

\begin{figure}[!t]
	\centering
	\includegraphics[width=0.9\linewidth]{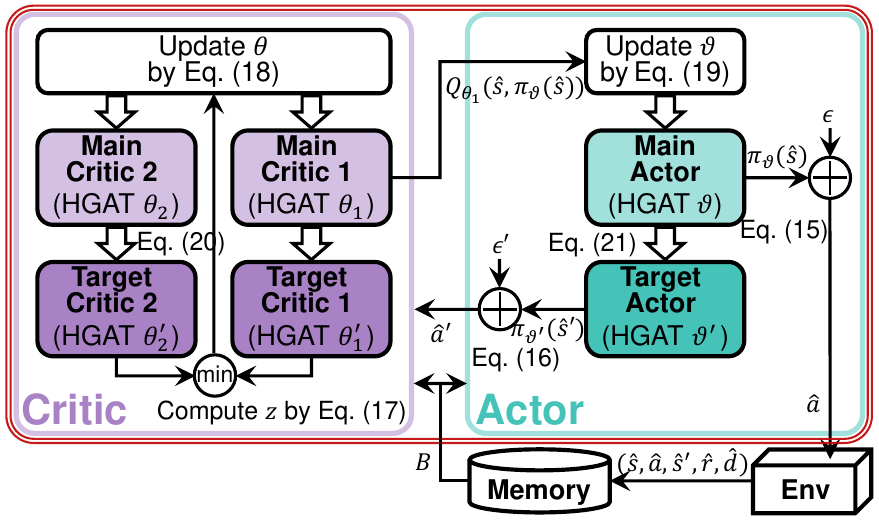}  
	\caption{TD3 framework.}
	\label{fig:TD3}
\end{figure}

We train the agent using the twin delayed deep deterministic policy gradient (TD3) framework \cite{fujimoto2018addressing}, known for its optimized performance and stability in continuous action spaces. TD3 enhances the actor-critic architecture, where an actor network suggests actions, and two critic networks evaluate these actions. Fig. \ref{fig:TD3} illustrates the interaction process of TD3, featuring an HGAT-enabled main actor network $\pi_\vartheta$, two main critic networks $Q_{\theta_i=1,2}$, and their corresponding target networks $\pi_{\vartheta^\prime}$ and $Q_{\theta_{i=1,2}^\prime}$. At each step, the main actor selects an action $\widehat{a}$ for state $\widehat{s}$ by adding Gaussian noise $\epsilon$ as
\begin{equation}
	\widehat{a}=\mathrm{clip}(\pi_\vartheta(\widehat{s})+\epsilon,0,1)
	\label{eq.main_actor_action}
\end{equation}
The AC-based environment then deploys the current SFC, updates the state to $\widehat{s}^\prime$, and provides a reward feedback $\widehat{r}$. Thereafter, $\widehat{s}$, $\widehat{a}$, $\widehat{s}^\prime$, $\widehat{r}$, together with a terminal indicator $\widehat{d}$ (marking the end of an episode) are stored in the memory. A batch of data $B$ is randomly sampled from this memory for training. We use the target actor to calculate the target action $\widehat{a}^\prime$ with added clipped noise $\epsilon^\prime$ as 
\begin{equation}
	\widehat{a}^\prime=\mathrm{clip}(\pi_{\vartheta^\prime}(\widehat{s}^\prime)+\mathrm{clip}(\epsilon^\prime,-\tau,\tau),0,1)
	\label{eq.target_actor_action}
\end{equation}
The target value $z$, used to evaluate the actor's performance, is computed using the minimum values from the two critic networks as
\begin{equation}
	z(\widehat{r},\widehat{s}^\prime,\widehat{d})=\widehat{r}+\zeta(1-\widehat{d}){\mathrm{min}}_{i=1,2}{Q_{\theta^\prime_i}(\widehat{s}^\prime,\widehat{a}^\prime)}
	\label{eq.compute_target}
\end{equation}
This helps fend off overestimation. The parameters $\theta_{i=1,2}$ of the main critic networks are updated using
\begin{equation}
	\nabla_{\theta_i} {|B|}^{-1} \sum_{(\widehat{s},\widehat{a},\widehat{s}^\prime,\widehat{r},\widehat{d})\in B}(Q_{\theta_i}(\widehat{s},\widehat{a})-z(\widehat{r},\widehat{s}^\prime,d))^2
	\label{eq.update_main_critic}
\end{equation}
Meanwhile, the main actor network's parameters are updated more slowly as
\begin{equation}
	\nabla_\vartheta {|B|}^{-1} \sum_{\widehat{s}\in B}{Q_{\theta_1}(\widehat{s},\pi_\vartheta(\widehat{s}))}
	\label{eq.update_main_actor}
\end{equation}
To ensure stability, TD3 employs a soft update mechanism for the target critic and actor networks, updating them gradually as
\begin{equation}
	\theta_{i=1,2}^\prime \leftarrow \eta \theta_i +(1-\eta) \theta_i^\prime
	\label{eq.soft_update_critic}
\end{equation}
\begin{equation}
	\vartheta^\prime\leftarrow \eta \vartheta + (1-\eta) \vartheta^\prime
	\label{eq.soft_update_actor}
\end{equation}

\subsection{Time Complexity Analysis}
The training phase of the OFA is performed offline, with its time complexity dependent on the number of training episodes and the number of SFCs. In this section, we focus on the time complexity of converged OFA during the online decision phase. Specifically, we analyze the two core components of OFA separately: the HGAT-enabled agent for adjusting AC edge weights and the AC-based environment for making deployment decisions for SFCs.

\textbf{The HGAT-enabled agent}: The HGAT-enabled agent is responsible for adjusting nine types of edge weights in the AC for each SFC. The time complexity of the agent is primarily influenced by the neural network structure, state dimension, and action space. Specifically, we set the number of attention layers for node-level and relation-level feature extraction on the CPN $G^\mathcal{S}=(N^\mathcal{S},L^\mathcal{S})$ as $E^\varepsilon$ and $E^\kappa$, with $V^\varepsilon$ and $V^\kappa$ hidden features and $M^\varepsilon$ and $M^\kappa$ attention heads, respectively. Moreover, the subsequent FCNN, used for dimensional adaptation with nine actions, consists of $E^\mathcal{F}$ layers with $V^\mathcal{F}$ neurons. The time complexity of the node-level attention module is mainly contributed by the dimensional transformation of node messages by trainable matrices $\vec{\sigma}$ and $\varUpsilon_{1/2}$. For a single attention head, calculating the attention score $\varepsilon$ for all links within three subgraphs using Eq. (\ref{eq.nodelevel_att}) contributes $O(|L^\mathcal{S}|\nu\omega(T V^\varepsilon+E^\varepsilon V^{\varepsilon 2}))$ to the time complexity. Additionally, updating the node message using Eq. (\ref{eq.nodelevel_sum}) enatails a time complexity of $O(|N^\mathcal{S}|(T V^\varepsilon+E^\varepsilon V^{\varepsilon 2}))$. Furthermore, applying multi-head attention mechanisms enables the agent to acquire multi-perspective attention perception, and the time complexity of node-level attention with $M^\varepsilon$ heads is $O(M^\varepsilon(|L^\mathcal{S}|\nu\omega+|N^\mathcal{S}|)(T V^\varepsilon+E^\varepsilon V^{\varepsilon 2}))$. Similarly, the time complexity of the relation-level attention module in Eq. (\ref{eq.relationlevel_att}), (\ref{eq.relationlevel_sum}) is $O(M^\kappa|N^\mathcal{S}|(V^\varepsilon V^\kappa+E^\kappa V^{\kappa 2}))$. Finally, the FCNN layers contribute $O(V^\mathcal{F}(|N^\mathcal{S}|V^\kappa+|\varTheta|+T|N^\mathcal{V}|+E^\mathcal{F}V^\mathcal{F}))$. Thus, the overall time complexity for the HGAT-enabled agent is obtained to be $O(M^\varepsilon V^\varepsilon(|L^\mathcal{S}|\nu\omega+|N^\mathcal{S}|)(T+E^\varepsilon V^\varepsilon) + M^\kappa V^\kappa|N^\mathcal{S}|(V^\varepsilon +E^\kappa V^\kappa) + V^\mathcal{F}(|N^\mathcal{S}|V^\kappa+|\varTheta|+T|N^\mathcal{V}|+E^\mathcal{F}V^\mathcal{F}))$. 

\textbf{The AC-based environment}: The deployment of each SFC is executed by Algorithm \ref{Alg:ac_routing} within the updated AC. The primary time complexity of the AC stems from the routing part, which is performed using the Dijkstra algorithm. The number of vertices involved in the routing on each floor is $|N^\mathcal{S}|(\omega+1+2(1+\rho \chi))$, which includes all vertices on one floor, and the vertices at the computing layer and the electrical layer on the next floor. For SFC $G^\mathcal{V}=(N^\mathcal{V},L^\mathcal{V})$, the above routing steps will loop $|N^\mathcal{V}|$ times. As the time complexity of the Dijkstra algorithm is proportional to the square of the number of vertices \cite{1194824}, the routing time complexity is $O(|N^\mathcal{V}|{|N^\mathcal{S}|}^2(\omega+\rho\chi)^2)$.


To summarize, the total time complexity of the OFA-HGAT algorithm is $O(M^\varepsilon V^\varepsilon(|L^\mathcal{S}|\nu\omega+|N^\mathcal{S}|)(T+E^\varepsilon V^\varepsilon) + M^\kappa V^\kappa|N^\mathcal{S}|(V^\varepsilon +E^\kappa V^\kappa) + V^\mathcal{F}(|N^\mathcal{S}|V^\kappa+|\varTheta|+T|N^\mathcal{V}|+E^\mathcal{F}V^\mathcal{F}) + |N^\mathcal{V}|{|N^\mathcal{S}|}^2(\omega+\rho\chi)^2)$.

\section{Performance Evaluation}
\label{sec:performance_evaluation}
In this section, we first describe the simulation setup and then elucidate the results.
\subsection{Simulation Setup}
\label{subsec:setup}
We construct a Python-based simulation environment in a computer with an Intel$^\circledR$ Core$^\text{TM}$ i9-12900K CPU to evaluate the comprehensive performance of OFA-HGAT. The settings of CPN resources, power consumption data, SFC requirements, and hyperparameters are listed as follows.
\begin{figure}[!t]
	\centering
	\includegraphics[width=1\linewidth]{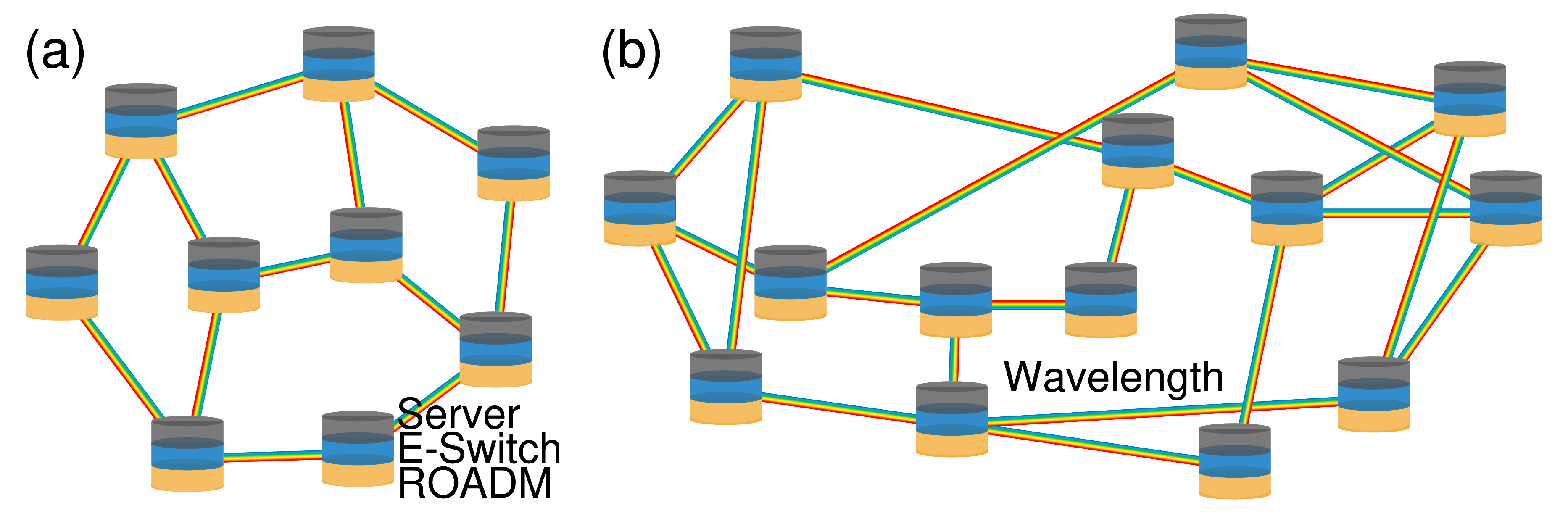}  
	\caption{(a) 9-node CPN; (b) 14-node CPN.}
	\label{fig:TOPOLOGY}
\end{figure}
\textbf{CPN Resources}: To evaluate the optimization performance and generalization ability of OFA-HGAT, we utilize a 9-node topology and a 14-node topology, as illustrated in Fig. \ref{fig:TOPOLOGY}. For the 9-node CPN, each node is equipped with $\rho = 3$ servers, each server hosting $\chi = 2$ GPUs with computing resources of 756 TFLOPS. Each link in the topology is equipped with $\nu=3$ parallel optical fibers, with each fiber providing $\omega=3$ 400 Gbps wavelengths dedicated to computing resources interconnection services. Correspondingly, two 400 Gbps QSFP-DD SR8 optical modules are deployed between the network card interfacing with each GPU and the E-switch equipped with 400 Gbps ports. Additionally, 400 Gbps QSFP-DD ZR optical modules are configured on the E-switch ports to support long-distance lightpath connections between ROADMs. For the 14-node CPN, we consider the same number of servers per node $\rho$ and GPUs per server $\chi$, as well as the number of optical fibers per link $\nu$, but increase the number of wavelengths per fiber to $\omega=5$.

\textbf{Power Consumption}: In Table \ref{tab:energy_setting}, we list the power consumed by the main components of CPN. Based on these values, we use Eqs. (\ref{Eq.Energy_XPU}) - (\ref{Eq.Energy_link}) to obtain the power consumption coefficients as $P^\alpha=342.875$ W, $P^\beta=413$ W, $P^\gamma=38.875$ W, $P^\delta=20$ W.

 \begin{table}[!t]
	\centering
	\caption{Power Consumption of CPN Components\label{tab:energy_setting}}
	\begin{tabular}{p{0.78cm}| p{4.65cm}| p{1.25cm}| p{0.54cm}}
		\hline
		Symbol & Component Description & Power (W) & Ref.\\
		\hline
		$P^x$ & 756 TFLOPS GPU & 300 & \cite{nvidia_H100}\\
		$P^c$ & Server with a motherboard and a CPU & 413 & \cite{SPEC}\\
		$P^e$ & 400 Gbps E-switch port & 18.875 & \cite{HUAWEI_eswitch}\\
		$P^d$ & ROADM node degree  & 20 & \cite{rivas2015cost}\\
		$P^s$ & 400 Gbps QSFP-DD SR8 optical module & 12 & \cite{Cisco_400G}\\
		$P^z$ & 400 Gbps QSFP-DD ZR optical module & 20 & \cite{ARISTA_400ZR}\\
		\hline
	\end{tabular}
\end{table}

\textbf{SFC Requirements}: In the 9-node network, the CPN infrastructure is co-built and shared among $|\varTheta|=3$ operators with their respective contributions $W$ being in the ratio $1:3:6$. The CPN slices rented by these operators are required to adopt L0 level isolation to ensure proper disassociation among the different operators. Each SFC request is randomly assigned to one of the operators, with isolation levels within the slice distributed among L1, L2, L3, and L4 levels with probabilities of $10\%$, $20\%$, $20\%$, and $50\%$, respectively. The source $X$ and destination $Y$ nodes of each SFC are randomly specified on $N^\mathcal{S}$. Additionally, the number of VNs $|N^\mathcal{V}|$ in each SFC is uniformly distributed within the range of [1, 4]. We make decisions for SFCs with dynamic requirements over a 24-hour period ($T=24$). This study utilizes a real-world traffic pattern from China Unicom and the resource demands for VNs $D^\mathcal{N}$ and VLs $D^\mathcal{L}$ in each SFC are scaled to (0, 100] Gbps for bandwidth and (0, 200] TFLOPS for computing resources. In the 14-node CPN, $|\varTheta|=5$ operators are considered with contributions $W$ being in the ratio $1:1:1:2:5$, but the other simulation parameters for SFCs are the same as those for the 9-node CPN.

\textbf{Hyperparameters}: The HGAT-enabled agent adopts $E^\varepsilon=3$ layers for node-level attention with $V^\varepsilon=48$ hidden features and $M^\varepsilon=3$ heads. Relation-level attention uses $E^\kappa=1$ layers with $V^\kappa=16$ output features and $M^\kappa=4$ heads. After extracting CPN features by HGAT, node messages $\varPhi^{\mathcal{N}\prime\prime\prime}$ are concatenated with SFC features and fed into $E^\mathcal{F}=4$ FCNN layers with $V^\mathcal{F}=(512, 256, 128, 9)$ hidden neurons. We set the learning rate as $\mathbb{L}=10^{-5}$, the clipping range parameter as $\epsilon=0.3$, and the batch size as $|B|=2^7$ in TD3.

\subsection{Results and Discussion}

To verify the effectiveness of core innovations in the OFA-HGAT algorithm, we employ a set of baseline methods for comparison, as listed below:

\textbf{OFA-GAT}: This baseline utilizes a state-of-the-art graph attention network (GAT)-enabled DRL agent to assist in edge weight decision-making within the AC, retaining only the node-level attention mechanism from the hybrid subgraph $G^{\mathcal{S},3}$. It is employed to evaluate the performance gains in optimization brought by the dual attention mechanism of HGAT in distinguishing rented and potential resources.

\textbf{FixedAC}: In this baseline, static edge weights are used in the AC as introduced in Section \ref{sec:slicing_model}. It is designed to verify the benefits of dynamic edge weights decided by the DRL agent in adapting to dynamic SFC requirements.

\textbf{ALT-HGAT}: This method adopts a classical alternating deployment strategy, using an HGAT-enabled DRL agent for VN embedding, while utilizing an AG for VL routing in multi-layer networks. It aims to evaluate the potential of the AC in integrating SFC deployment decisions to achieve global optimization.

\textbf{ALT-GAT} \cite{Ma2023JOCN}: This ALT strategy employs a DRL agent driven by GAT for VN embedding, replacing HGAT in the ALT-HGAT method, to serve as evidence of HGAT’s optimization performance within the ALT framework. 

\textbf{NodeRank} \cite{Zhang7255258embedding}: As a classical heuristic ALT strategy for SFC deployment, this method ranks nodes based on the remaining resources of the nodes and their adjacent links. VNs are sequentially embedded on the nodes with the highest aggregate remaining resources, while VLs are still routed using the AG.

We now present the simulation results and a brief discussion thereof.

\subsubsection{Convergence Performance}

\begin{figure}[!t]
	\centering
	\includegraphics[width=0.8\linewidth]{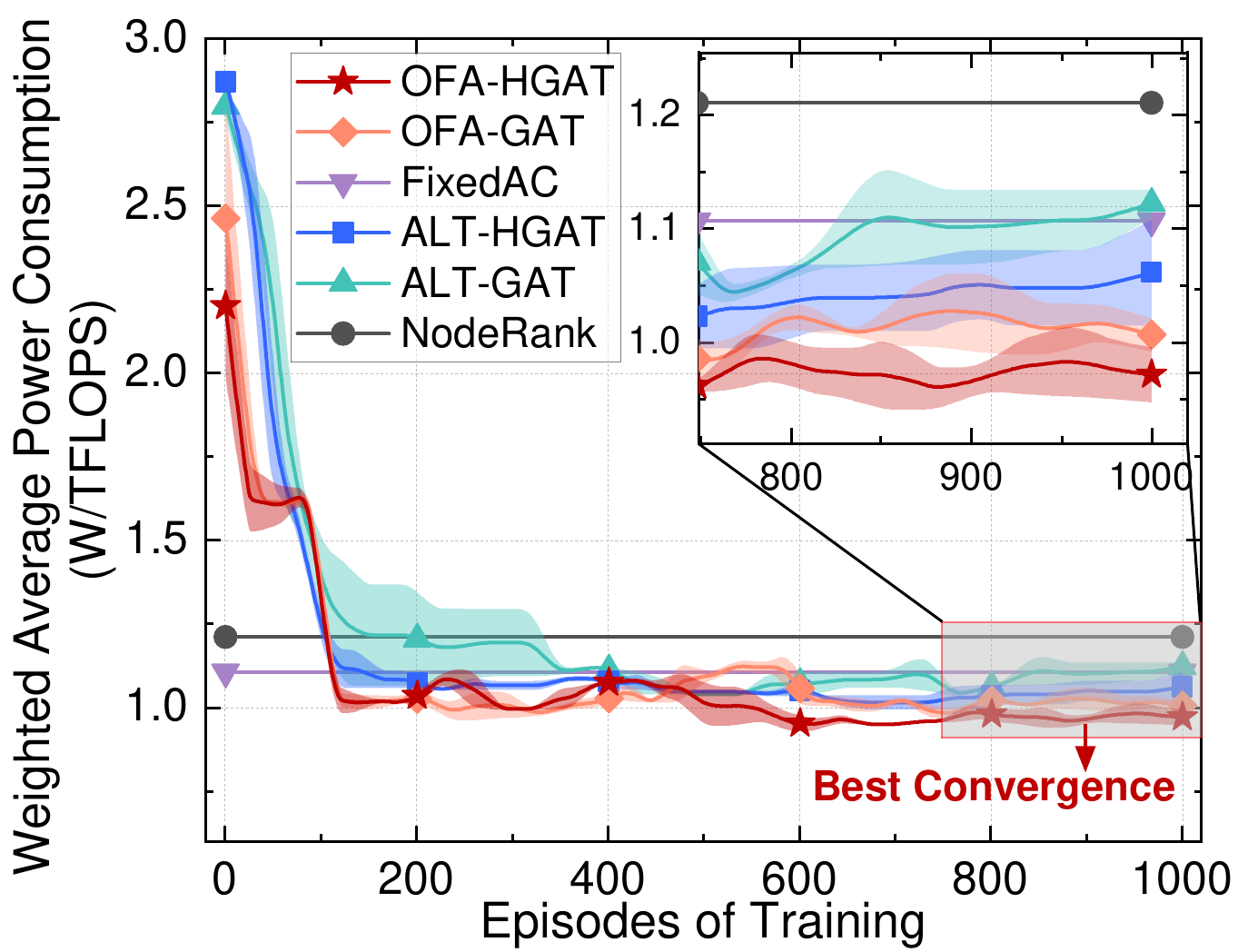}  
	\caption{Variation in contribution-weighted average power consumption with increasing training episodes in 9-node CPN.}
	\label{fig:JLTConvergence}
\end{figure}

We initially assess the convergence treads of OFA-HGAT alongside the five baselines described above. For model training, 50 SFCs are randomly generated and deployed in the 9-node CPN, following the specifications listed in Section \ref{subsec:setup}. We use three random seeds to initialize the weights of the neural network during the training phase of these DRL-enabled algorithms. The contribution-weighted average power consumptions for these algorithms are smoothed over each training episode, as depicted in Fig. \ref{fig:JLTConvergence}. After 1000 training episodes, all algorithms exhibit stable convergence curves. Both the OFA and ALT frameworks show that algorithms incorporating DRL decision-making significantly outperform their corresponding heuristic algorithms (i.e., OFA-HGAT and OFA-GAT converge better than FixedAC, ALT-HGAT and ALT-GAT are better than NodeRank). Notably, FixedAC exhibits a significant advantage over NodeRank. The convergence results of the two DRL-enabled OFA algorithms (OFA-HGAT and OFA-GAT) are also superior to those of the DRL-enabled ALT algorithms (ALT-HGAT and ALT-GAT). That indicates that the AC can support intelligent decisions by DRL with comprehensive modeling of each SFC deployment, thereby achieving joint optimization of each VN embedding and VL routing from a global perspective. The comparison between the convergence curves of OFA-HGAT and OFA-GAT, as well as the comparison between ALT-HGAT and ALT-GAT, indicates that HGAT has greater potential than classical GAT. By differentially perceiving rented and potential resources, HGAT-enabled algorithms achieve more optimal resource scheduling, thereby resulting in better convergence in terms of reduced weighted average power consumption.

\subsubsection{Effect of Number of SFCs}

\begin{figure}[!t]
	\centering
	\includegraphics[width=0.8\linewidth]{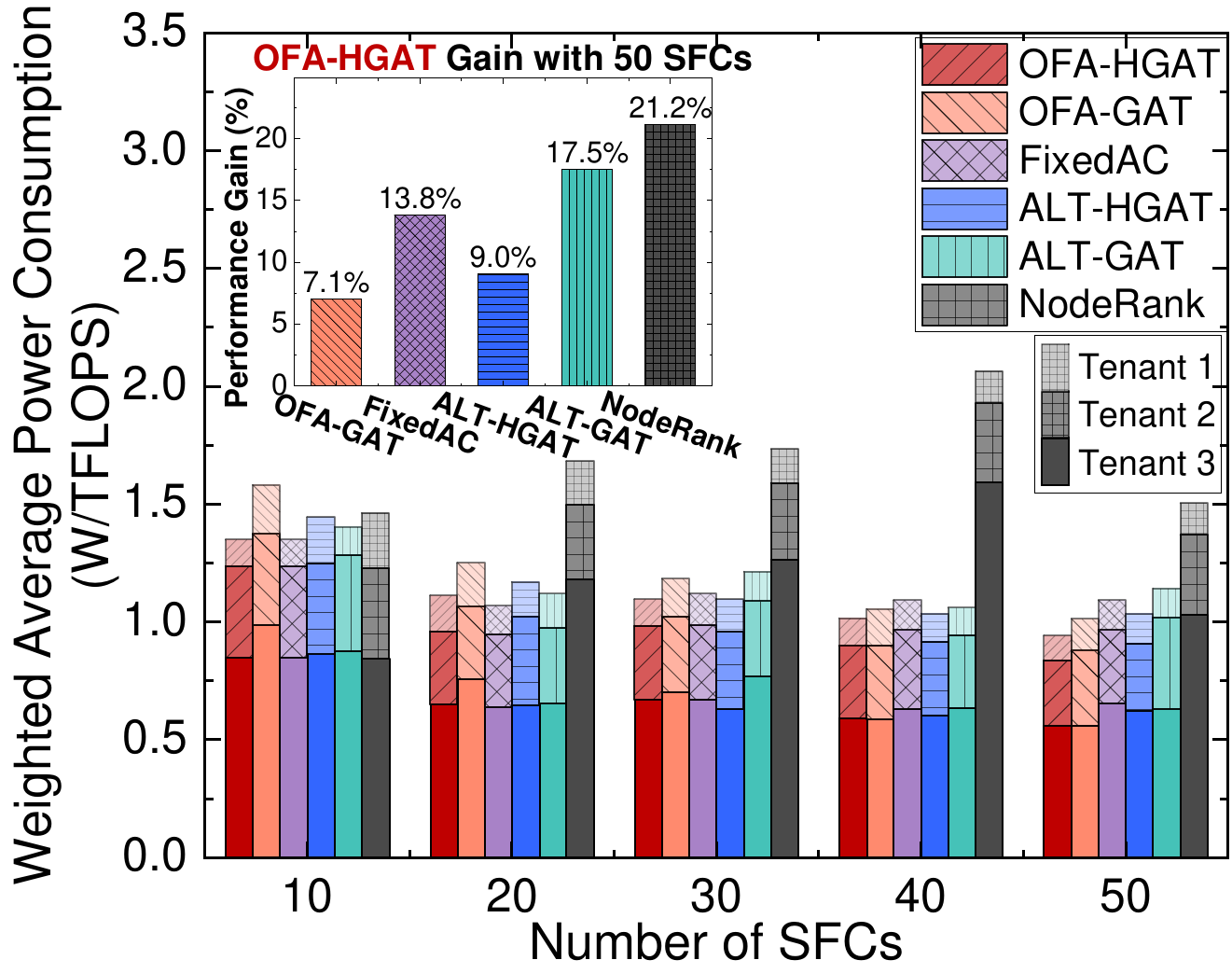}  
	\caption{Variation in contribution-weighted average power consumption as the number of deployed SFCs increases. Here, the inset subgraph depicts the performance gain (percentage power reduction) achieved by the OFA-HGAT algorithm compared to the baselines listed on the inset x-axis with 50 SFCs.}
	\label{fig:JLTWeightedAverage}
\end{figure}
\begin{figure}[!t]
	\centering
	\includegraphics[width=0.8\linewidth]{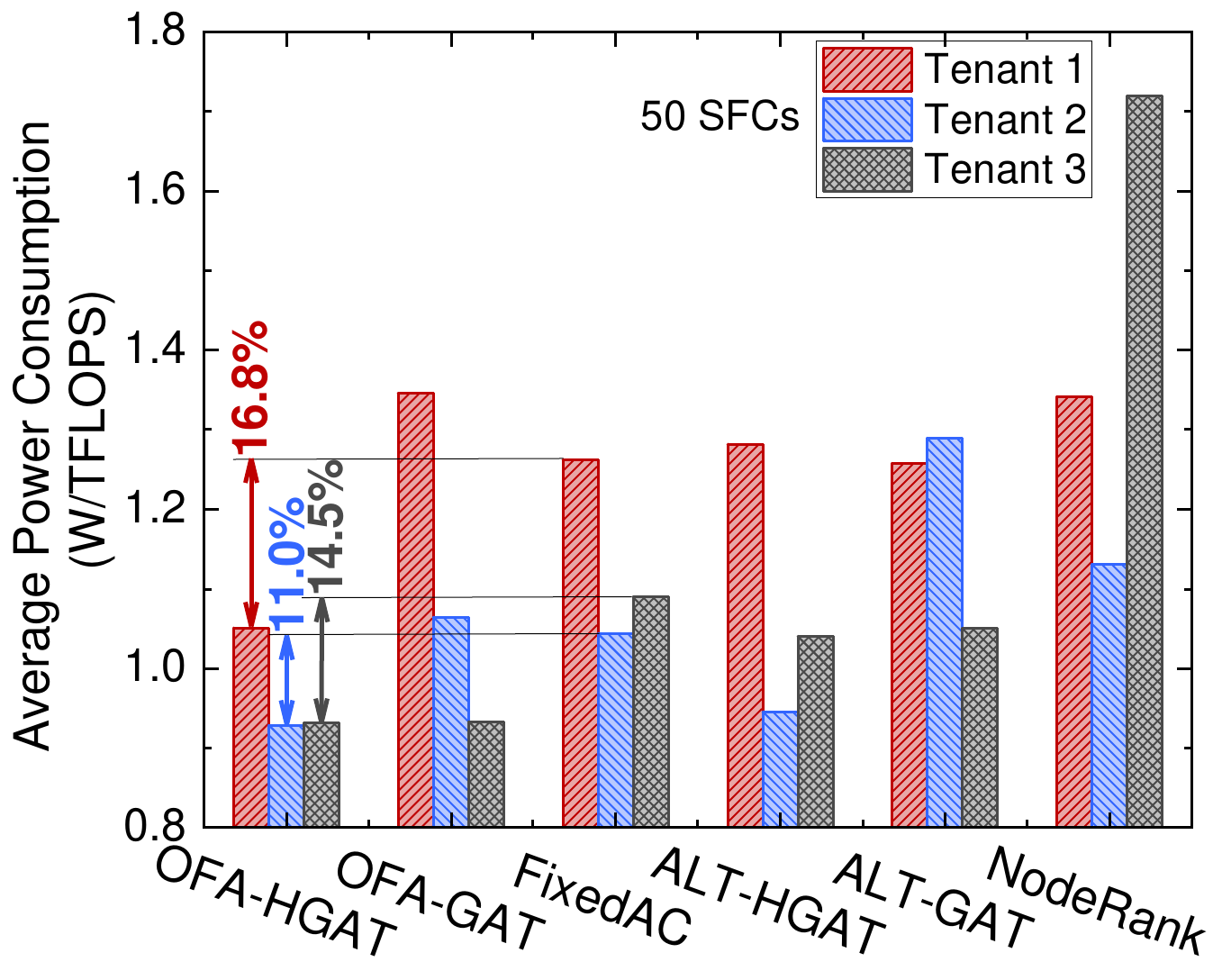}  
	\caption{Average power consumption of each tenant using different algorithms with 50 SFCs.}
	\label{fig:JLTUnitCost}
\end{figure}

\begin{figure*}[htbp]
	\centering
        \begin{minipage}{0.49\linewidth}
            \centering
            \begin{overpic}[width=0.75\textwidth]{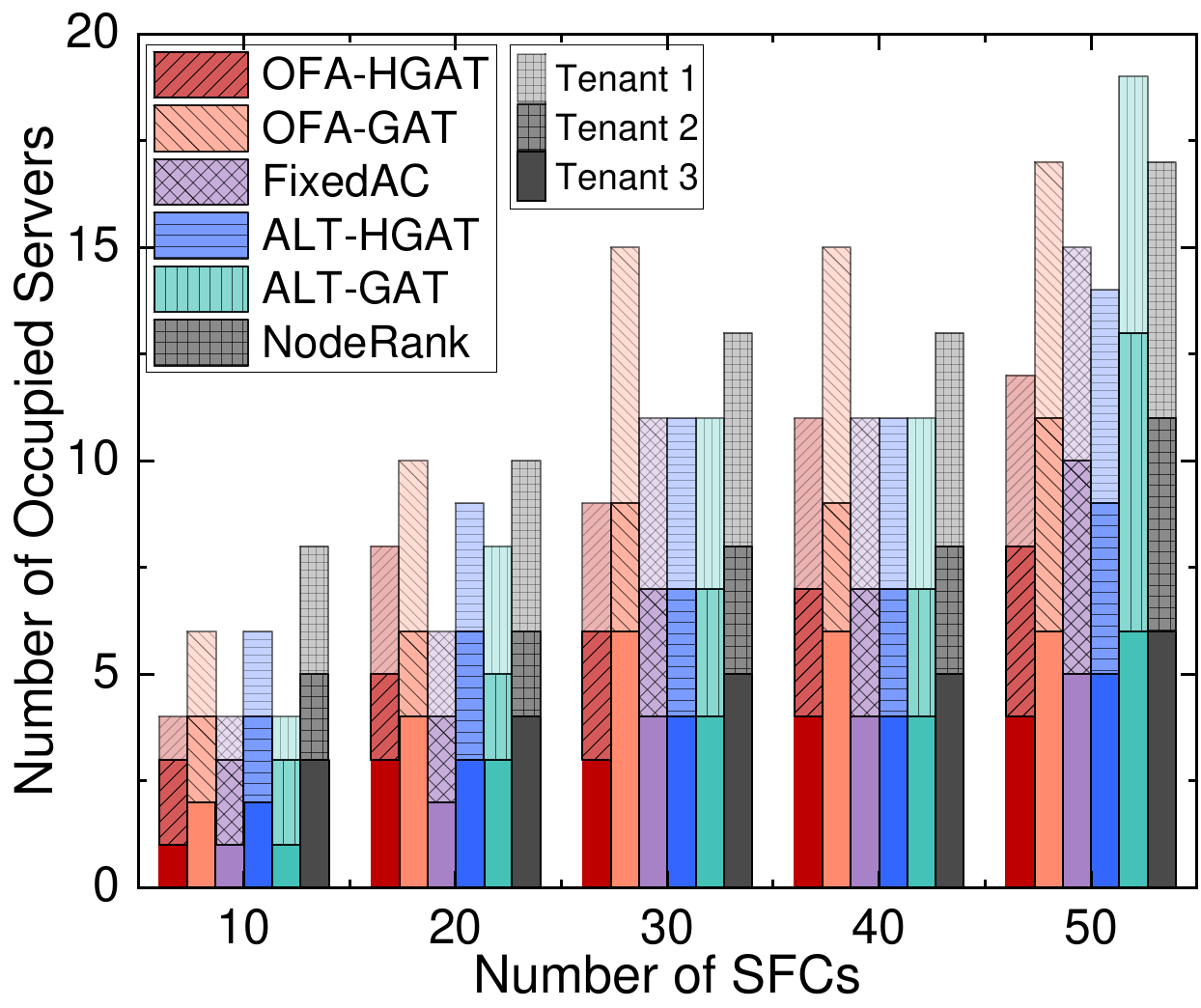}
			\put(0,0){(a)}
		\end{overpic}
        \end{minipage}
        \begin{minipage}{0.49\linewidth}
            \centering
                \begin{overpic}[width=0.75\textwidth]{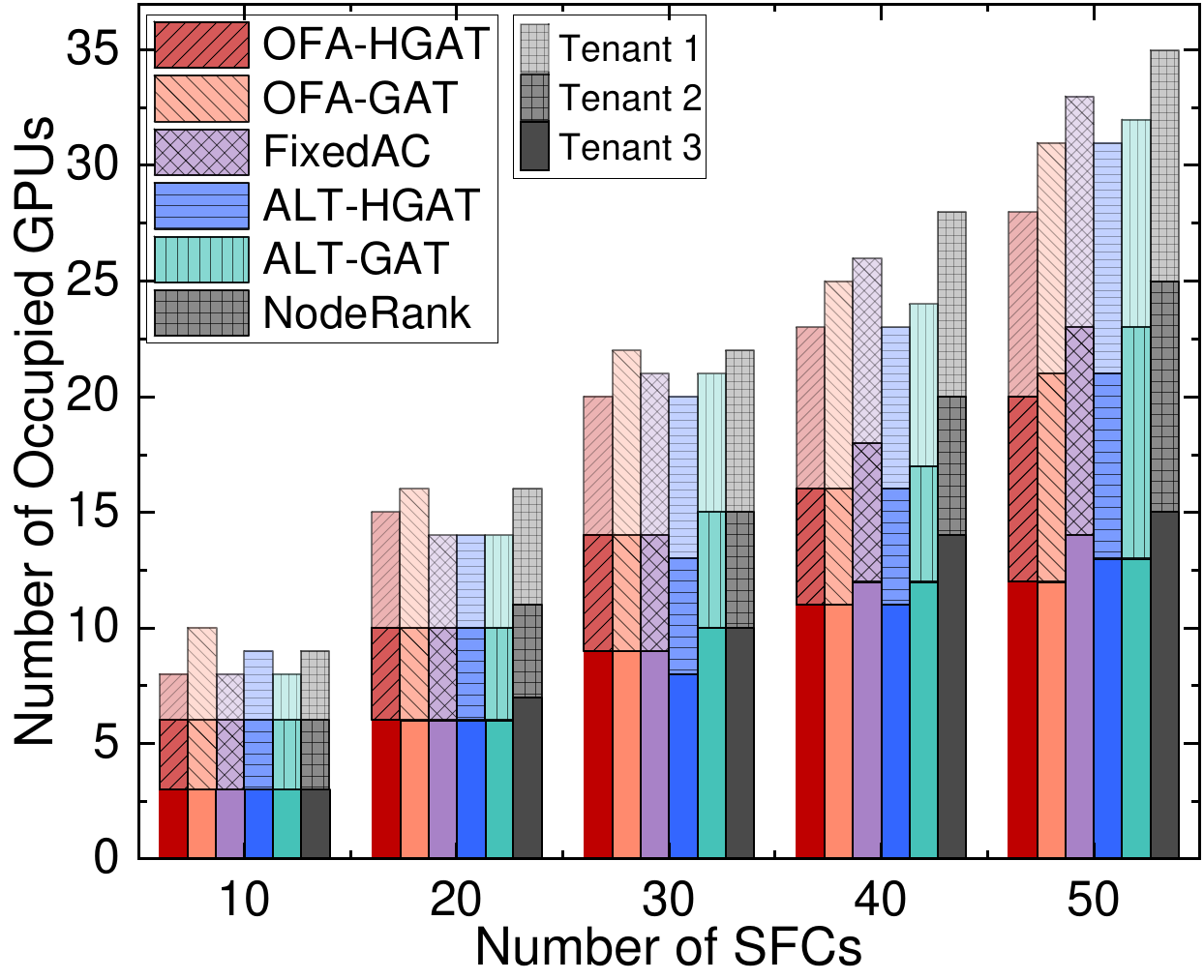}
			\put(0,0){(b)}
		\end{overpic}
        \end{minipage}

                \begin{minipage}{0.49\linewidth}
            \centering
		\begin{overpic}[width=0.75\textwidth]{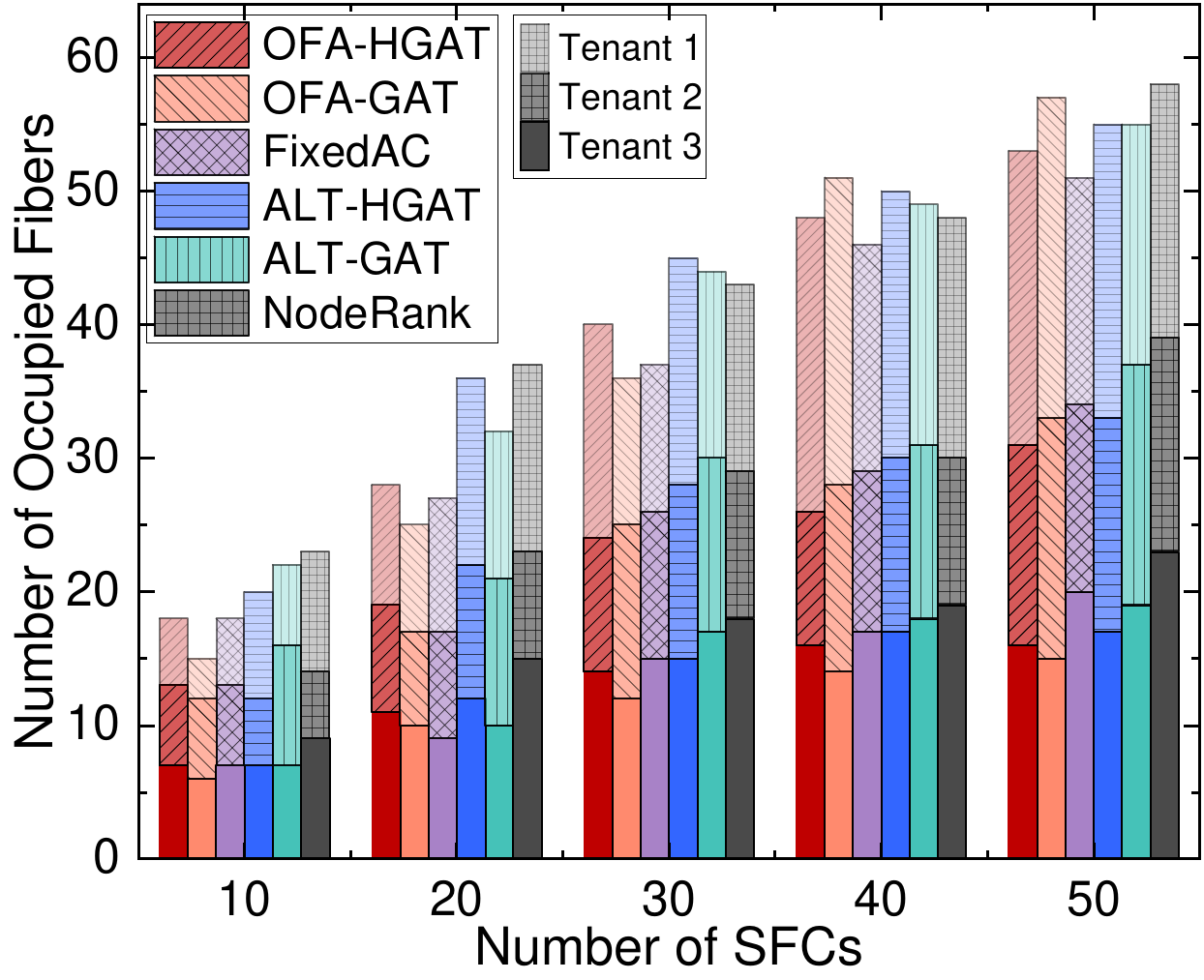}
			\put(0,0){(c)}
		\end{overpic}            
        \end{minipage}
        \begin{minipage}{0.49\linewidth}
            \centering
		\begin{overpic}[width=0.75\textwidth]{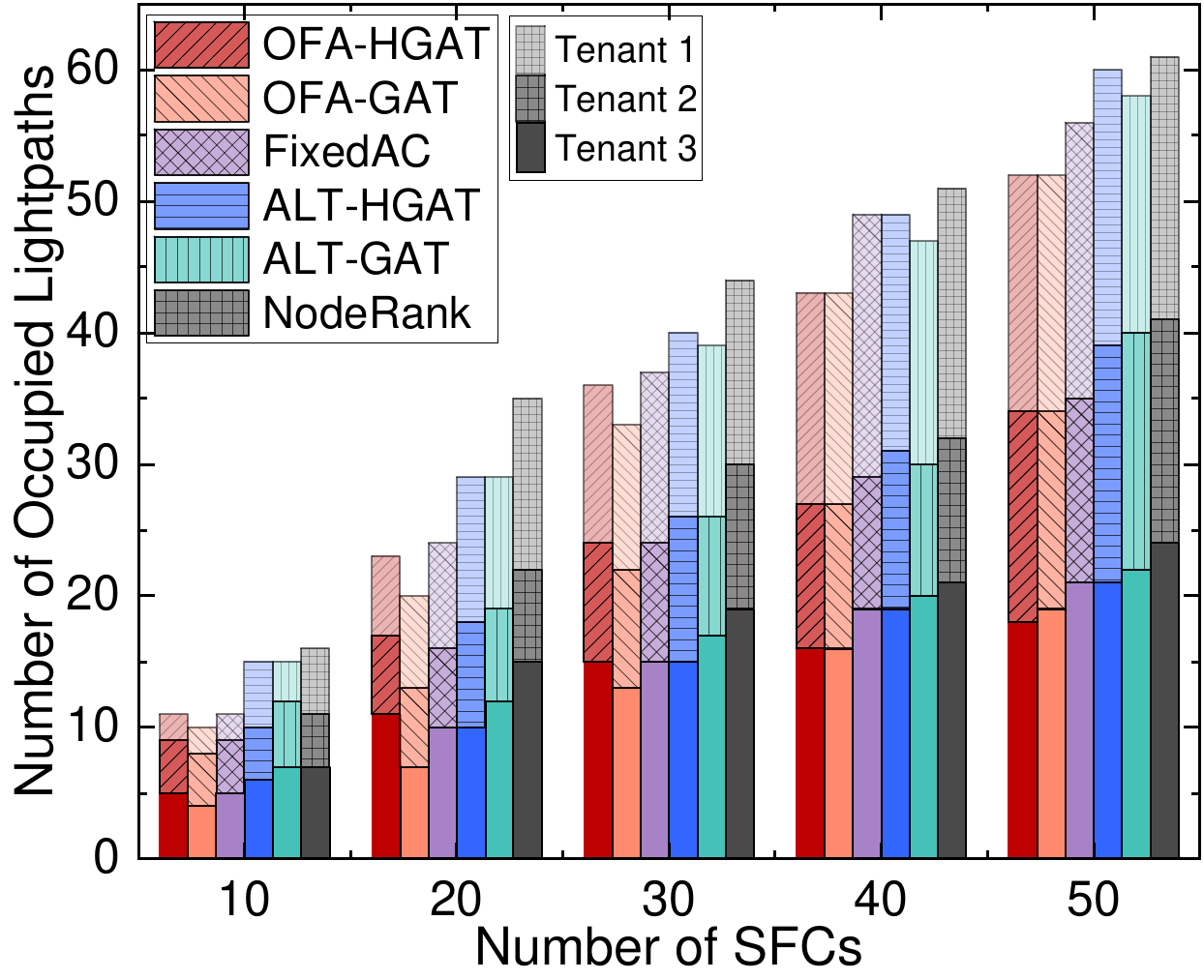}
			\put(0,0){(d)}
		\end{overpic}            
        \end{minipage}
 	\caption{Variation in the number of (a) servers; (b) GPUs; (c) optical fibers; and (d) lightpaths, rented by each tenant for different algorithms as the number of SFCs increases.}
	\label{fig:specific_effectiveness}
\end{figure*}	
We evaluate the optimization performance of all converged DRL-enabled algorithms and two heuristic algorithms with 50 SFCs used in training. In Fig. \ref{fig:JLTWeightedAverage}, we compare the weighted average power consumption during the sequential deployment of these 50 SFCs. As SFCs are deployed one by one, the average power consumption generally shows a downward trend due to increasing resource utilization. After deploying all 50 SFCs, the proposed OFA-HGAT algorithm with the best convergence performance (as shown in Fig. \ref{fig:JLTConvergence}) achieves the lowest weighted average power consumption of 0.94 W/TFLOPS (as shown in Fig. \ref{fig:JLTWeightedAverage}). Specifically, for each slice, OFA-HGAT achieves optimal average power consumption values of 1.05 W/TFLOPS, 0.93 W/TFLOPS, and 0.93 W/TFLOPS for Tenants 1, 2, and 3, respectively, as shown in Fig. \ref{fig:JLTUnitCost}. We also study the performance gain in terms of the reduction in weighted average power consumption obtained when the proposed OFA-HGAT algorithm is compared with other algorithms. This is depicted in the inset subgraph of Fig. \ref{fig:JLTWeightedAverage} for 50 SFCs. With the integration of two core components: the HGAT-enabled agent and the AC-based environment, OFA-HGAT achieves a reduction in weighted average power consumption by 21.2\% compared to the representative heuristic strategy NodeRank and by 17.5\% compared to the existing DRL-based baseline ALT-GAT. In addition, we test OFA-GAT and ALT-HGAT as ablation experiments for the OFA-HGAT to verify the individual advantages of these two core components. OFA-HGAT exhibits performance gains of 7.1\% and 9.0\% in the deployment of 50 SFCs, respectively. This highlights the significance of HGAT-enabled graph perception with distinguishing resource attributes for adaptive AC edge weight assignment. Moreover, it underscores the importance of the AC architecture for integrated optimization modeling of the deployment of all VNs and VLs within each SFC. While OFA-HGAT generally maintains optimal performance with increasing numbers of SFCs, we observe slightly higher weighted average power consumption for 20 SFCs compared to FixedAC. This behavior stems from OFA-HGAT's strategy of leveraging the HGAT-enabled agent to continuously explore and learn within the AC-enabled environment, aiming for global optimization. OFA-HGAT strategically pre-allocates new resources for slices, facilitating power-saving deployments for subsequent SFCs. This approach ultimately achieves optimal deployment strategies that minimize global weighted average power consumption across all SFCs. 

As shown in Fig. \ref{fig:JLTUnitCost}, by employing OFA-HGAT instead of FixedAC, the average power consumption of the three slices is reduced by 16.8\%, 11.0\%, and 14.5\%, respectively. This demonstrates that adaptive edge weights implemented by the HGAT-enabled DRL agent better accommodate current SFC requirements and CPN states, leading to more effective optimization decisions than static edge weights, thereby benefiting all tenants. We also observe that OFA-GAT reduces average power consumption by 14.3\% compared to FixedAC for Tenant 3, while power consumption for Tenants 1 and 2 increases by 6.6\% and 2.0\%, respectively. This is because the reward function $\widehat{r}$ of the OFA framework employs contribution-weighted power consumption, thereby prioritizing the power consumption optimization of high-contribution tenants, which adversely impacts the low-contribution Tenants 1 and 2.

In Fig. \ref{fig:specific_effectiveness}, we depict the variation in the number of servers, GPUs, optical fibers, and lightpaths rented in each tenant's slice when the total number of SFCs is increased. We infer that,  across all three slices at 50 SFCs, the proposed OFA-HGAT algorithm requires the least amount of resources in terms of servers, GPUs, and lightpaths, only slightly underperforming compared to FixedAC in the case of occupied optical fibers. This enables OFA-HGAT to minimize the total power consumption of the activated resources across the three slices, thereby achieving optimal resource utilization efficiency and average power consumption as shown in Fig. \ref{fig:JLTUnitCost}. Moreover, to evaluate the power consumed by these resources, we multiply the number of resources by their respective unit power consumption. We deduce that the computing resources, namely servers and GPUs, constitute the majority (77.6\% - 93.8\%) of power consumption for each slice. This is attributable to the high unit power demand of these two equipment.   

\subsubsection{Effect of OEO Conversions}
\begin{figure}[!t]
	\centering
	\includegraphics[width=0.75\linewidth]{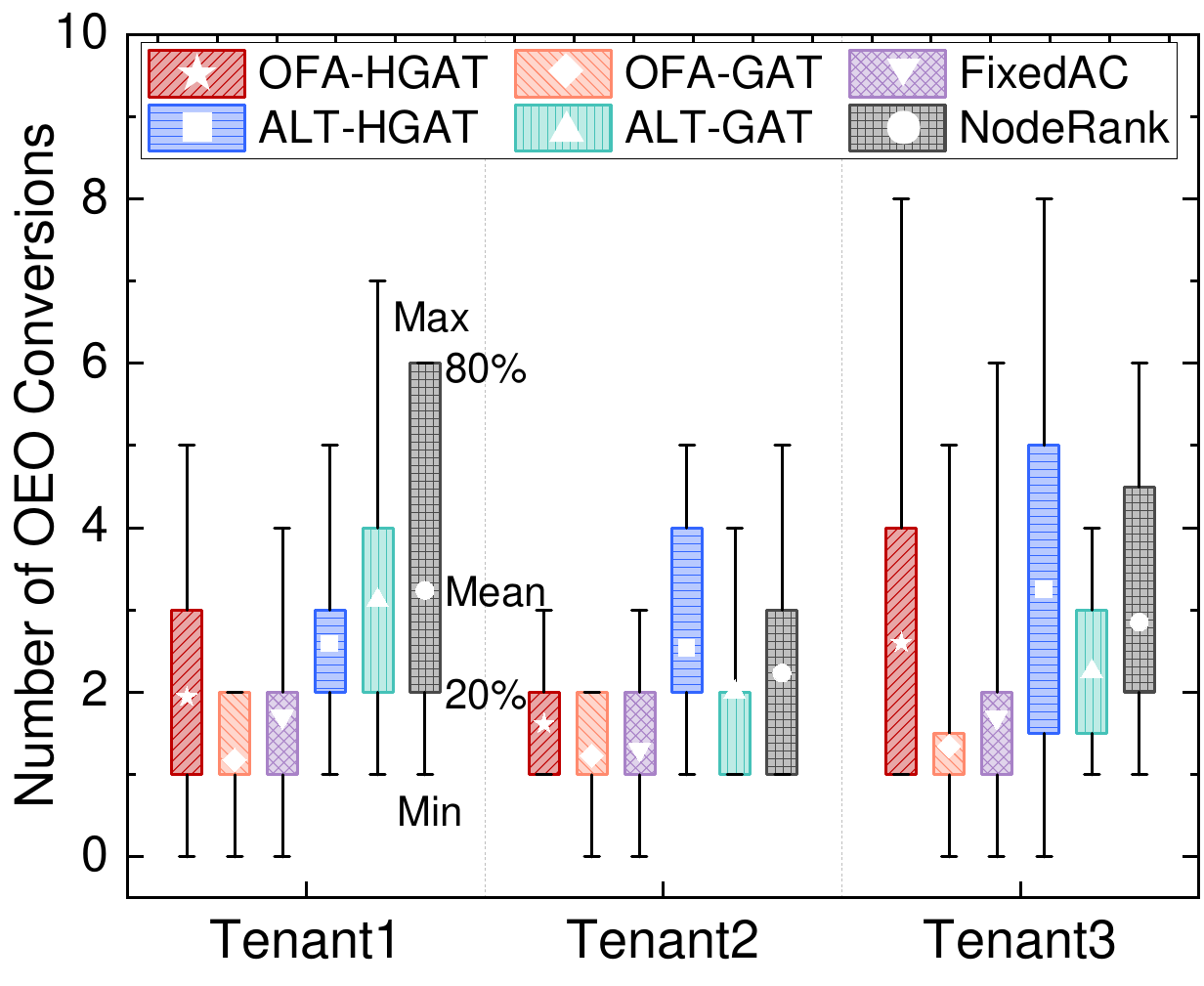}  
	\caption{Number of OEO conversions for each tenant using different algorithms with 50 SFCs.}
	\label{fig:JLTNumberOEO}
\end{figure}
In multi-layer CPNs, the route from the ingress E-switch port at the source node to the egress E-switch port at the destination node often traverses multiple lightpaths. These lightpaths facilitate wavelength convergence, traffic grooming, and execution of computing tasks for VNs in servers to support SFC requests. Electronic processing at the E-switches occurs between these lightpaths, involving OEO conversions. Frequent OEO conversions directly deteriorate the quality of service. A reduction in OEO conversions can mitigate latency, jitter, and power consumption costs associated with E-switches \cite{Zheng1204640OEO, YU2014341}. Fig. \ref{fig:JLTNumberOEO} illustrates the number of OEO conversions for each SFC request of three tenants. We deduce that the algorithms in the OFA framework generally result in deployment strategies with fewer OEO conversions than the corresponding algorithms in the ALT framework (i.e., algorithms driven by the same neural network-enabled DRL agents or heuristic algorithms). Moreover, as depicted in Fig. \ref{fig:specific_effectiveness} (d), the number of lightpaths of algorithms in the OFA framework is less than that of algorithms in the ALT framework. This is because the optimization strategy of the ALT framework fails to adequately consider the deployment of other VNs and VLs when deploying a specific VN. Consequently, the established lightpaths are less suited to the entire SFC request, leading to VLs being deployed across more lightpaths, thereby increasing the number of OEO conversions. In contrast, the OFA framework integrates these considerations into an AC model, enabling the collaborative optimization of the complete SFC embedding from a global perspective. We also observe that the OFA-HGAT algorithm, which achieves optimal weighted power consumption, entails the highest number of OEO conversions among the algorithms within the OFA framework. This is because our approach involves weighted power consumption optimization for the entire CPN, and to save on rented computing resources (which constitute the majority of the power consumption), VLs have to deploy on multiple lightpaths to connect rented servers.


\subsubsection{Optimization Principle Analysis}
\begin{figure}[!t]
	\centering
	\includegraphics[width=0.75\linewidth]{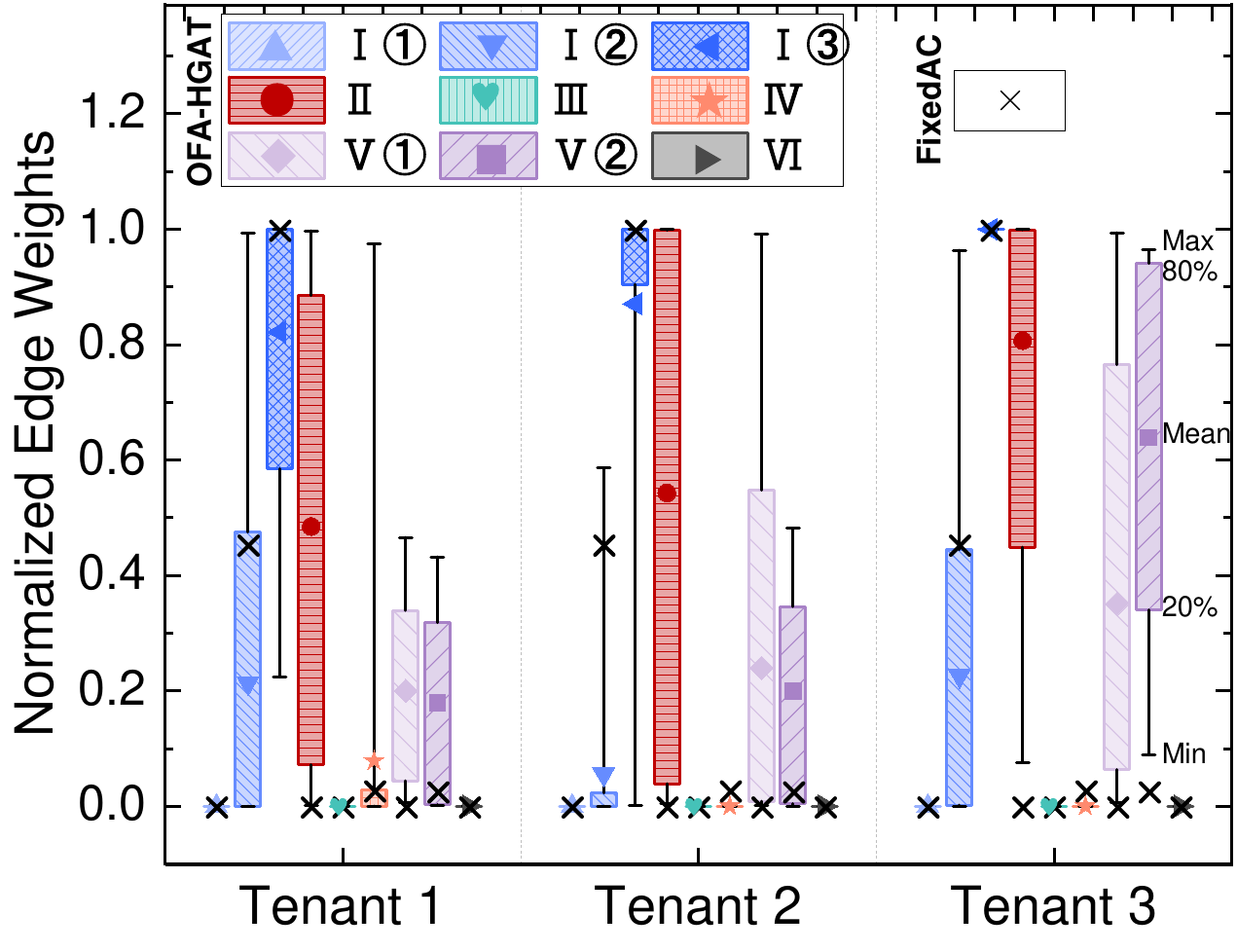}  
	\caption{Edge weights of AC for each tenant using OFA-HGAT and FixedAC algorithms with 50 SFCs.}
	\label{fig:JLTEdgeWeightfig}
\end{figure}

 Examining the edge weights assigned to tenants with varying contributions reveals the principles behind the optimization. As discussed earlier, the FixedAC algorithm sets edge weights based on the power consumption of each equipment, independent of tenant contributions, resulting in uniform weights across all SFCs. In contrast, the proposed OFA-HGAT dynamically adjusts the AC edge weights according to the varying requirements of SFCs and the distinct contributions of the tenants. In Fig. \ref{fig:JLTEdgeWeightfig}, we analyze the normalized edge weights of the AC for 50 SFCs belonging to three isolated tenants, as determined by the convergent OFA-HGAT algorithm, and compare them with the static edge weights applied in FixedAC (marked by ``$\times$"). For De-/MXEs III and LPE VI, associated with established lightpaths, as well as EBEs I\ding{172} for rented XPUs in rented servers, both FixedAC and OFA-HGAT assign weights close to zero. This indicates a consistent preference for using established lightpaths for VLs and rented XPUs for VNs, thereby avoiding additional equipment rentals and mitigating power consumption. For Tenant 3, who exhibits the highest contribution (60\%), OFA-HGAT significantly increases the weight of WLEs in a potential fiber V\ding{173} relative to WLEs in a rented fiber V\ding{172}, substantially reducing the need for new optical fibers. This suggests that higher-contribution tenants are more inclined to reuse rented optical fibers or established lightpaths to minimize costs. Conversely, for lower-contribution tenants, the weight of edge V\ding{172} is marginally higher than that of V\ding{173}, indicating a propensity to construct longer direct lightpaths that meet the wavelength continuity constraint. This results in fewer OEO occurrences, even if it means activating more optical fibers. Furthermore, as tenant weights increase, the average weight of EBEs I\ding{174} for potential XPUs in potential servers also rises. This trend indicates that tenants with higher contributions are more likely to transfer computing resource requirements to rented XPUs connected by lightpaths when local servers are not yet rented, thereby saving on server rental costs. However, if none of the established lightpaths connect to the rented XPUs, the positively correlated weights of V\ding{172} and V\ding{173} with tenant weight suggest that lower-weight tenants prioritize deploying VNs on rented servers located farther from the source and destination nodes of the requests. They achieve connectivity by establishing new lightpaths, thereby ensuring that higher-weight tenants have priority access to servers closer to their requests, reducing the rental costs of their links.


\subsubsection{Generalization Ability Across Requests}

\begin{figure}[!t]
	\centering
	\includegraphics[width=0.8\linewidth]{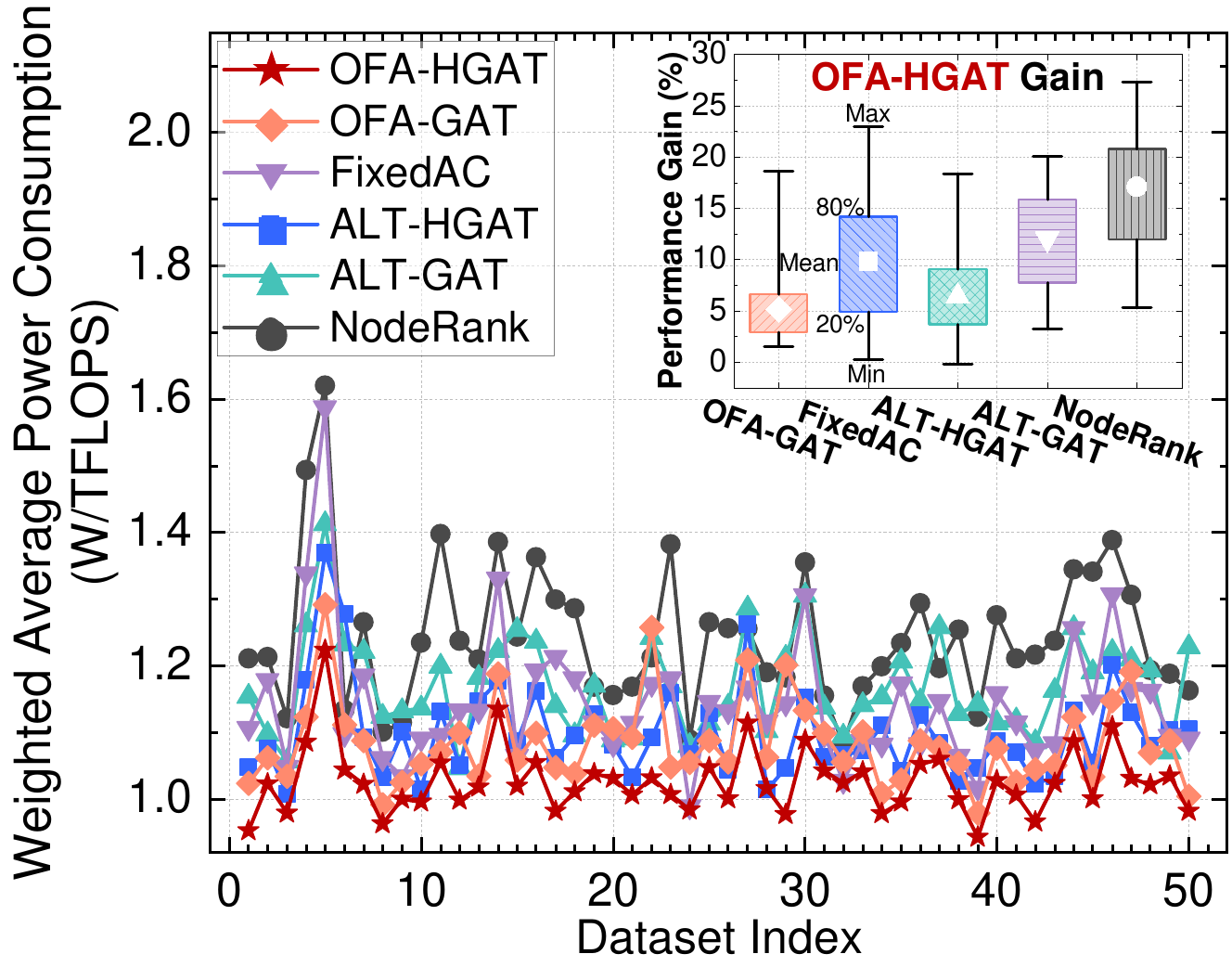}  
	\caption{Contribution-weighted average power consumption on 50 datasets of three tenants with a 1:3:6 contribution ratio. Here, the inset subgraph depicts the performance gain (percentage power reduction) achieved by the OFA-HGAT algorithm compared to the baselines listed on the inset x-axis.}
	\label{fig:JLTDiffDatabase}
\end{figure}
\begin{figure}[!t]
	\centering
	\includegraphics[width=0.8\linewidth]{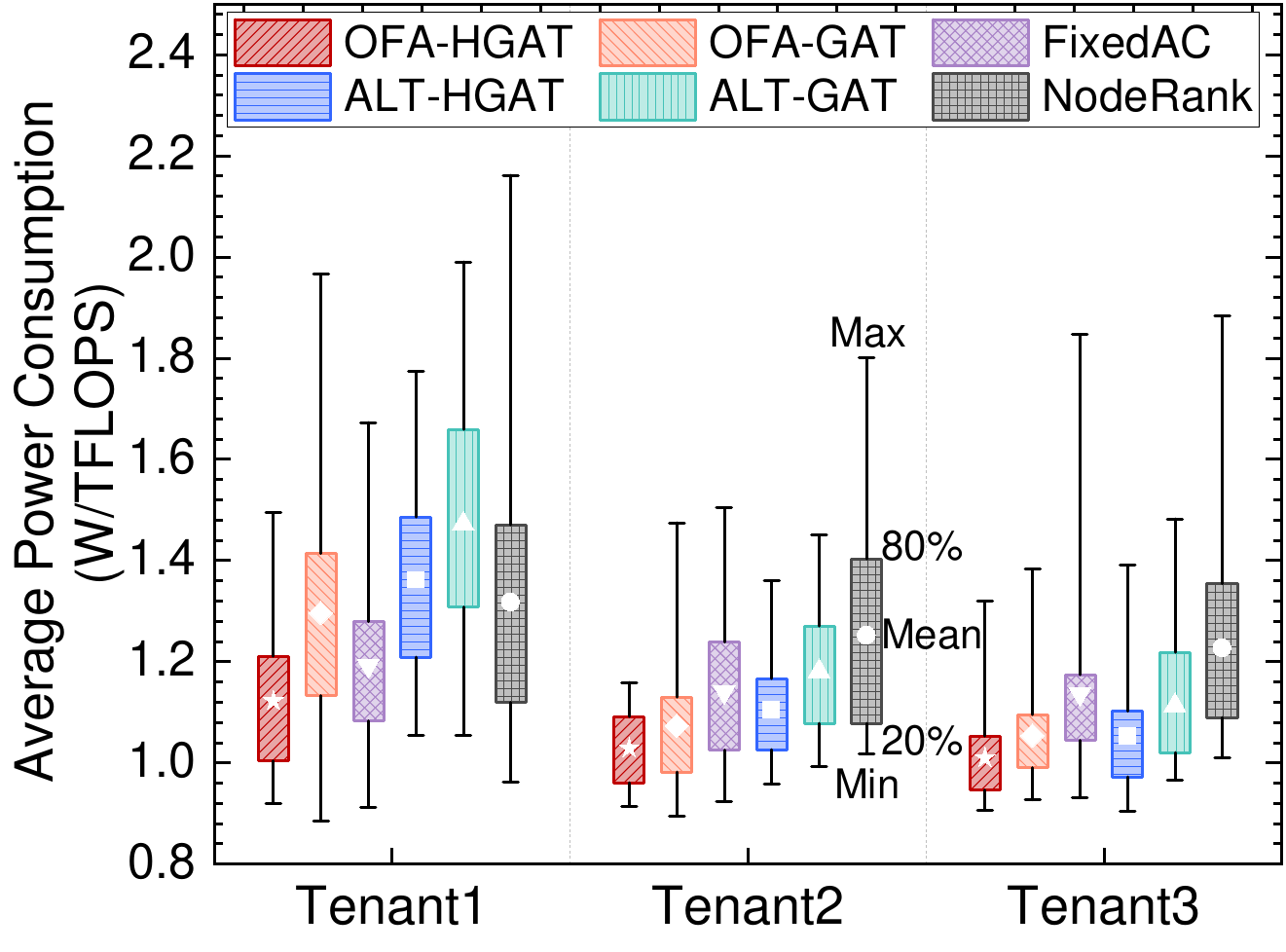}  
	\caption{Average power consumption of three tenants with a 1:3:6 contribution ratio on 50 datasets using different algorithms.}
	\label{fig:JLTDiffUnitCost}
\end{figure}
\begin{figure}[!t]
	\centering
	\includegraphics[width=0.8\linewidth]{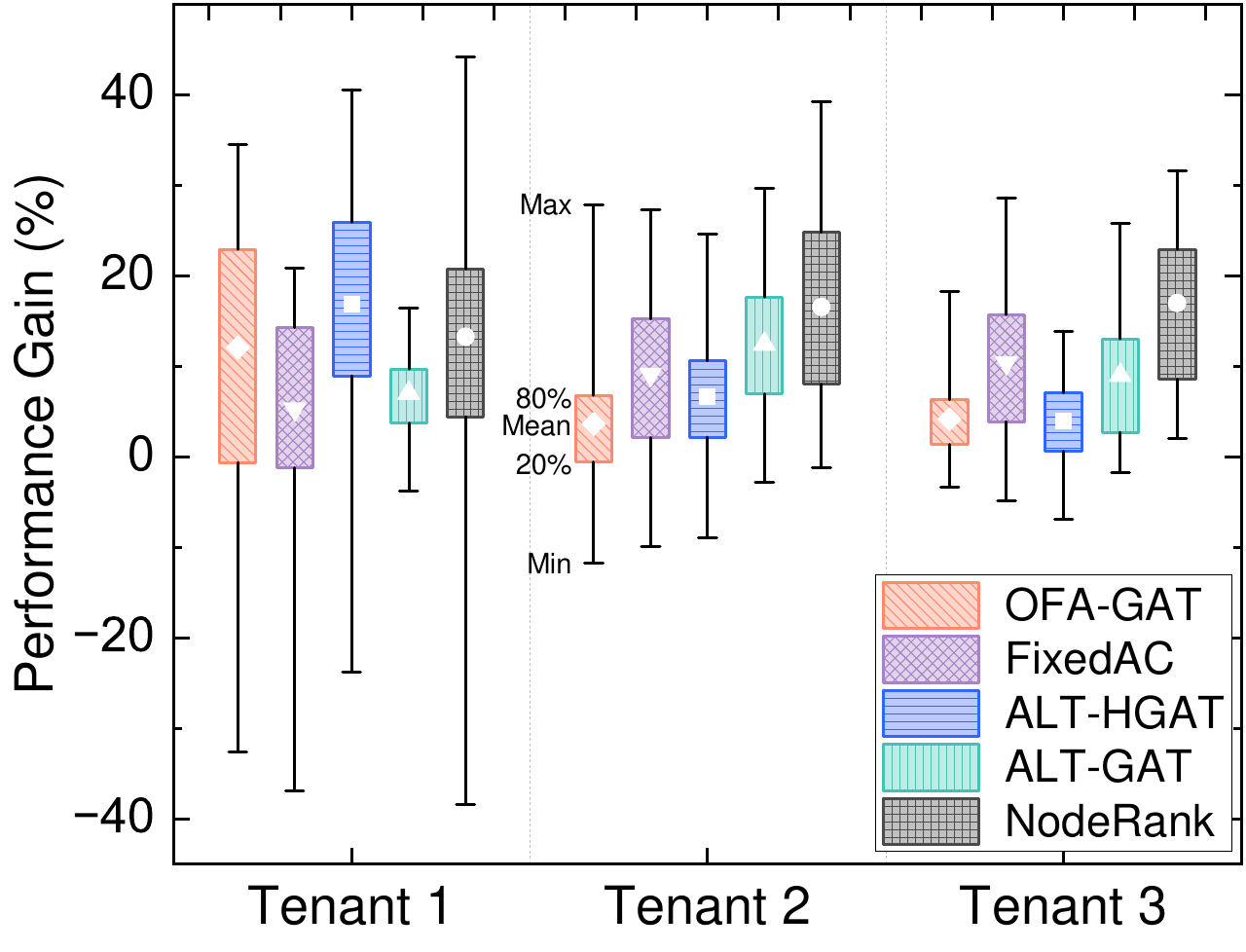}  
	\caption{Performance gain (percentage power reduction) achieved by the OFA-HGAT algorithm compared to the baselines listed in the legend. Here, we consider three tenants with a 1:3:6 contribution ratio on 50 datasets.}
	\label{fig:JLTDiffUnitGain}
\end{figure}

We randomly generate 50 datasets with 50 SFCs each following the SFC requirements outlined in Section \ref{subsec:setup} to test the generalization ability across different SFC datasets. Fig. \ref{fig:JLTDiffDatabase} illustrates the power consumption for different algorithms with the datasets of three tenants having a 1:3:6 contribution ratio. The inset subgraph in Fig. \ref{fig:JLTDiffDatabase} shows that the proposed OFA-HGAT algorithm consistently retains power savings when generalizing to other datasets, outperforming the baseline algorithms—OFA-GAT, FixedAC, ALT-HGAT, ALT-GAT, and NodeRank—by an average of 5.2\%, 9.9\%, 6.5\%, 12.0\%, and 17.1\%, respectively. Figs. \ref{fig:JLTDiffUnitCost} and \ref{fig:JLTDiffUnitGain} illustrate the specific average power consumption per tenant and the performance gains of OFA-HGAT compared to the baseline algorithms, respectively. The results indicate that OFA-HGAT achieves the lowest average average power consumption for each tenant's slice across all 50 datasets. However, we also observe that for tenants with smaller contributions (e.g., Tenant 1), the optimization performance of OFA-HGAT is occasionally inferior to the baseline algorithms in certain datasets. Nonetheless, as the contribution weight of tenants increases, the lower bound of OFA-HGAT’s performance optimization also rises, indicating a tendency for OFA-HGAT to prioritize optimization for higher-contribution tenants. These findings suggest that OFA-HGAT not only excels in overall power efficiency but also demonstrates a generalization ability across different SFC datasets.

\begin{figure}[!t]
	\centering
	\includegraphics[width=0.8\linewidth]{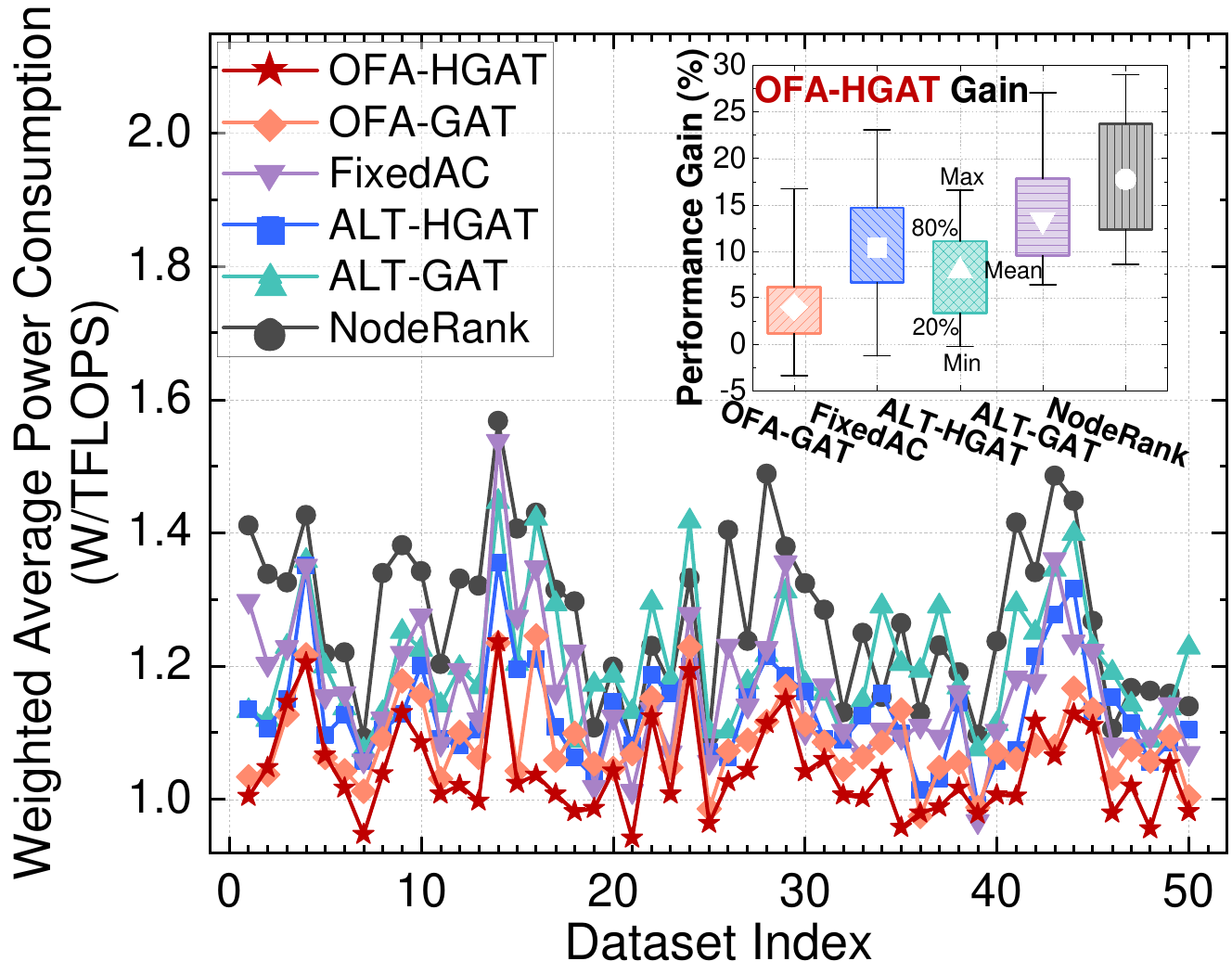}  
	\caption{Contribution-weighted average power consumption on 50 datasets of three tenants with varying contribution ratios. Here, the inset subgraph depicts the performance gain (percentage power reduction) achieved by the OFA-HGAT algorithm compared to the baselines listed on the inset x-axis.}
	\label{fig:JLTDiffData_random_contr}
\end{figure}
To validate the algorithm’s performance in network scenarios with tenants in different contribution ratios, we repeat the analysis done in Fig. \ref{fig:JLTDiffDatabase} but with varying contribution ratios of the three tenants in each dataset. The results are presented in Fig. \ref{fig:JLTDiffData_random_contr} which shows that OFA-HGAT exhibits the lowest weighted average power consumption in the majority of datasets. We also infer that, on average, OFA-HGAT achieves improvements of 4.1\%, 10.5\%, 7.8\%, 13.3\%, and 17.8\% compared to the five major baselines, including OFA-GAT, FixedAC, ALT-HGAT, ALT-GAT, and NodeRank, respectively, as depicted in the inset subgraph of Fig. \ref{fig:JLTDiffData_random_contr}. This demonstrates the generalization capability of the OFA-HGAT algorithm in handling diverse tenant scenarios, which can be attributed to the DRL agent’s ability to make self-adaptive decisions regarding AC edge weights based on the perception of SFC states.

\subsubsection{Generalization Ability Across Topologies}

\begin{figure}[!t]
	\centering
	\includegraphics[width=0.8\linewidth]{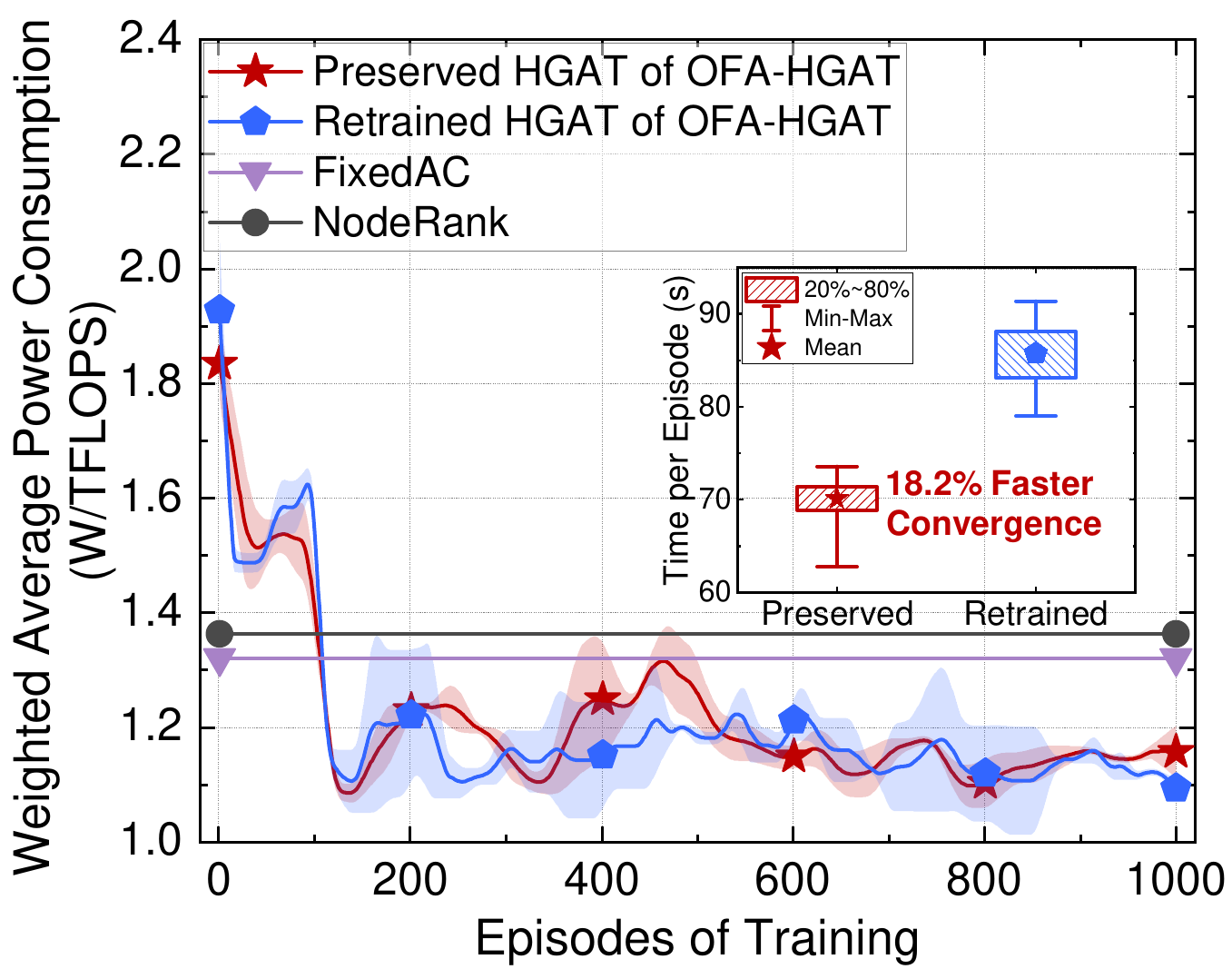}  
	\caption{Contribution-weighted average power consumption with different training episodes in 14-node CPN. Here, the inset subgraph depicts the training time per episode for OFA-HGAT models with preserved and retrained HGAT weights. }
	\label{fig:JLTBigTopo}
\end{figure}

\begin{figure}[!t]
	\centering
	\includegraphics[width=0.8\linewidth]{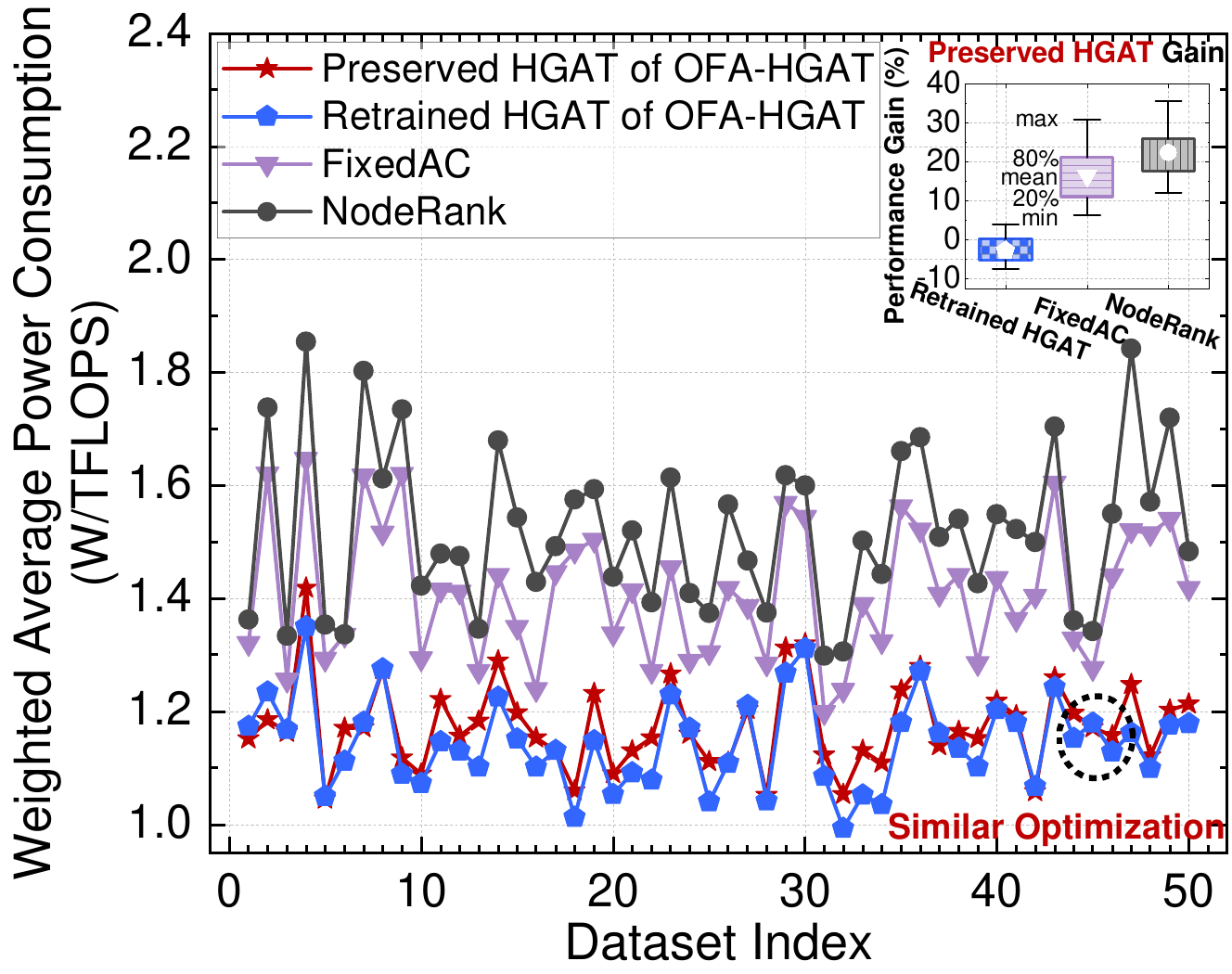}  
	\caption{Contribution-weighted average power consumption on 50 datasets of five tenants with a 1:1:1:2:5 contribution ratio. Here, the inset subgraph depicts the performance gain (percentage power reduction) achieved by the preserved OFA-HGAT model compared to others listed on the inset x-axis.}
	\label{fig:JLTBIGDiff}
\end{figure}

We verify the generalization ability of the proposed OFA-HGAT algorithm across different CPN topologies. We save the HGAT weights that converged in the 9-node CPN and restore them for the 14-node CPN with 100 random SFCs. The input dimension of the attached FCNN is redesigned to accommodate the increase in the number of tenants and the size of CPN. We test OFA-HGAT with preserved HGAT weights and retrained HGAT weights as a set of contrast experiments. From their convergence curves shown in Fig. \ref{fig:JLTBigTopo}, it can be observed that the OFA-HGAT with preserved HGAT weights starts with better performance during training and eventually converges to a similar contribution-weighted average power consumption as the OFA-HGAT with retrained HGAT weights. The inset subgraph in Fig. \ref{fig:JLTBigTopo} illustrates that, since additional training of the HGAT model is not required, the OFA-HGAT with preserved HGAT weights reduces the training time per episode by 18.2\% compared to the retrained OFA-HGAT, achieving faster convergence. 

Finally, we test both converged OFA-HGAT models on 50 sets of random SFC datasets, using FixedAC and NodeRank as baselines. As shown in Fig. \ref{fig:JLTBIGDiff}, the OFA-HGAT with retrained HGAT model clearly demonstrates superior performance, while the OFA-HGAT with preserved HGAT weights still shows suboptimal performance. Moreover, the inset subgraph depicts that the OFA-HGAT model with preserved weights from the 9-node CPN reduces the contribution-weighted average power consumption by 16.4\% and 22.3\%, as compared to the heuristic-based FixedAC and NodeRank, respectively. This demonstrates that the HGAT model can generalize to different topologies, achieving similar optimization performance with faster training.

\section{Conclusion}
\label{sec:conclusion}
This paper proposes the OFA-HGAT algorithm to implement a CWO mechanism-driven incremental SFC request-oriented slice deployment strategy in multi-layer CPNs. Specifically, the OFA-HGAT algorithm models the deployment of each SFC within each slice as an AC, and leverages the HGAT-enabled DRL to adaptively adjust the edge weights of each AC based on the differentiated perception of resources in various renting states within the network. The self-adaptive AC further performs the joint optimization of deploying all VNs and VLs for each SFC while simultaneously completing the incremental construction of slices. We formulate the contribution-weighted average power consumption as the optimization objective of the OFA-HGAT algorithm and employ a set of DRL-based and heuristic baselines. Simulation results show that the OFA-HGAT algorithm reduces weighted average power consumption by 21.2\% compared to a heuristic strategy NodeRank and 17.5\% compared to an existing DRL-based baseline with 50 SFCs. Ablation studies confirm that the AC and the HGAT-enabled agent contribute reductions of 7.1\% and 9.0\% in weighted average power consumption, respectively. We also show that the AC model in OFA-HGAT benefits from fewer OEO conversions. Additionally, we analyze the optimization principles of the OFA-HGAT algorithm by examining the edge weights determined by the HGAT-enabled agent. The OFA-HGAT algorithm also generalizes well across different requests and networks, proving to be a flexible and cost-effective solution for incremental SFC request-oriented slice deployment in multi-layer CPNs. In the future, we will explore large-scale, large-wavelength-count, and multi-domain slicing deployments and service provisioning strategies to meet the needs for low-complexity real-time deployment needs for extensive computing services.
\bibliography{2024sample}

\vfill

\end{document}